\documentclass[
aps,
prd,
twocolumn
]{revtex4-2}

\newcommand{\beqa}{\begin{eqnarray}}
\newcommand{\eeqa}{\end{eqnarray}}

\usepackage{amsmath, amssymb, amsbsy, mathtools, amsthm, bm}
\usepackage{mathrsfs}
\usepackage{xfrac}

\usepackage{graphicx}
\usepackage{float}

\usepackage{array}
\usepackage{booktabs}
\usepackage{tabularx}
\usepackage{dcolumn}

\usepackage{caption}
\usepackage{subcaption}
\usepackage{ragged2e} 

\usepackage{xcolor}
\usepackage{pifont}

\usepackage{tikz}
\usetikzlibrary{shapes.geometric, arrows.meta, positioning}

\tikzstyle{box} = [rectangle, draw=black, rounded corners, minimum width=3cm, minimum height=1cm, align=center]

\tikzstyle{arrow} = [thick, -{Latex[length=3mm, width=2mm]}]

\usepackage[T1]{fontenc}
\usepackage[english]{babel}
\usepackage[autostyle, english=american]{csquotes}
\MakeOuterQuote{"}

\usepackage{natbib}
\usepackage{hyperref}
\hypersetup{colorlinks=true,citecolor=blue,urlcolor=blue,linkcolor=blue}

\usepackage{etoolbox}
\apptocmd{\sloppy}{\hbadness 10000\relax}{}{}

\def\be{\begin{equation}}
\def\ee{\end{equation}}

\begin{document}

\title{Differential Alcock-Paczy\'nski-Ethrington tests: Joint analysis using a Gaussian Process based semi-parametric approach}

\author{Pankaj Chavan}\email[E-mail: ]{chavanpankaj09@gmail.com}
\author{Tapomoy Guha Sarkar}
\email[E-mail: ]{tapomoy1@gmail.com}
\affiliation{Department of Physics, Birla Institute of Technology and Science - Pilani, Rajasthan, India}

\begin{abstract}
The Alcock--Paczy\'nski (AP) test and the Etherington distance-duality relation provide complementary, largely geometric consistency tests of the cosmological distance--redshift relation. We introduce a joint Alcock–Paczy\'nski and Etherington (APE) test to investigate the consistency of cosmic expansion geometry and the distance-duality relation using baryon acoustic oscillations (BAO) and Type Ia supernovae (SNe Ia). Since distinct expansion histories can yield identical Alcock–Paczy\'nski (AP) parameters at a given redshift, we formulate a differential AP test that tracks the redshift evolution of departures from a fitted flat \(\Lambda\)CDM cosmology. Using only anisotropic DESI DR2 BAO measurements, we find a suppression of approximately \(9\%\) in the relative AP distortion between the pivot redshift \(z_\ast=0.510\) and a broad minimum near \(z\simeq1\), with peak local significances of \(2.8\sigma\) and \(2.0\sigma\) for the sequential ensemble and parallel bootstrap methods, respectively. We jointly reconstruct the differential AP and Etherington statistics using Gaussian process regression, retaining their covariance without prescribing an expansion history or assuming distance duality. Their logarithmic sum eliminates the explicit dependence on the transverse BAO distance, enabling a calibration-independent comparison between SN Ia distances and the prediction from radial BAO and fiducial AP evolution. Over \(0.70\lesssim z\lesssim0.97\), the SN Ia distance estimate lies between the two BAO estimates with a  probability exceeding \(90\%\), reaching \(97\)–\(98\%\) near \(z\simeq0.8\). At higher redshifts, the SN Ia and transverse BAO estimates approach agreement while the AP departure persists. The APE test thus reveals an evolving relative ordering of cosmological distances inaccessible to either test individually, providing a complementary diagnostic for interpreting evidence for evolving dark energy.
\end{abstract}

\maketitle

\section{Introduction} 
Galaxy surveys \cite{Adame_DESI_Data_2025, Cole2005, Zhao_2016_eBOSS} measure angular positions and redshifts. To infer the three-dimensional distribution of galaxies, one converts angular and redshift separations into comoving distances using a fiducial cosmology. 
The Alcock--Paczy\'nski (AP) test~\cite{Alcock1979} exploits the fact that an intrinsically spherical object can appear elongated or compressed along the line of sight if an incorrect cosmology is used to infer its dimensions. 
In a spatially flat Friedmann--Lema\^itre--Robertson--Walker (FLRW) universe, the AP observable $F(z)$ is the ratio of the transverse distance $D_M= (1+z)D_A$ and the Hubble distance $c/H(z)$, where $D_A$ is the angular diameter distance. The AP parameter, thus compares the expansion rate at the source redshift with the expansion history integrated along the line of sight.

The Etherington distance-duality relation compares two ways of measuring the distance to a given redshift. The flux of a source of known luminosity determines its luminosity distance $D_L$, while the angle subtended by a known transverse length determines the angular diameter distance $D_A$. Etherington's reciprocity theorem~\cite{Etherington1933} relates the areas of light bundles obtained by interchanging source and observer for light propagation along null geodesics~\cite{Uzan2004}.
To obtain distance duality from reciprocity, one must also assume cosmic transparency. This means that photon number is conserved within the beam~\cite{Bassett2004,More2009}. For a transparent line of sight, $D_L=(1+z)^2D_A$ at every redshift. This result holds independently of the gravitational field equations and assumption of spatial homogeneity and isotropy. The Etherington test measures the fractional difference between the inferred $D_L$ and the value predicted from $D_A$. 
Absorption by dust, scattering out of the beam, or conversion of photons into axionlike particles can reduce the flux while leaving $D_A$ unchanged~\cite{Bassett2004,Avgoustidis2010}. If attenuation is the only effect, a positive optical depth  therefore makes the source appear more distant causing a violation of the Etherington relation $\eta(z) = D_L/
(1 + z)^2 D_A = 1$ even when geometrical reciprocity holds.

Type~Ia supernovae (SNe~Ia) and baryon acoustic oscillations (BAO) have made it possible to apply these tests over a common redshift range. The SN~Ia luminosity distance--redshift relation provided the first evidence for accelerated expansion~\cite{Riess1998,Perlmutter1999}. The detection of the acoustic feature in galaxy clustering~\cite{Cole2005,Eisenstein2005} provided a comoving standard ruler,  which allows independent  measurement of cosmological distances~\cite{Seo2003,Weinberg2013}. Anisotropic BAO analyses measure $D_M/r_d$ and $D_H/r_d$, where $r_d$ is the sound horizon at the baryon drag epoch~\cite{Alam2017,DESI2025}. Their ratio directly yields the AP observable without requiring a calibration of $r_d$.

A central difficulty in extracting the AP signal from galaxy clustering is that peculiar velocities also generate anisotropy in redshift space~\cite{Kaiser1987,Ballinger1996,Matsubara1996, hamilton1998linear}.
The different redshift dependence of the geometric and velocity contributions have been exploited to constrain dynamical dark energy using the extended AP test~\cite{Li2016}. Using a tomographic analysis of the full correlation function,  the AP data alone, however remain consistent with a constant dark energy equation of state~\cite{DongPark2026}. The AP test has also been applied to void--galaxy correlations~\cite{Nadathur2019} and proposed for redshifted 21-cm maps~\cite{Nusser2005,Barkana2006}. At higher redshift,($z=2.33$)  AP measurement with $1\%$ precision  using DESI (DR 2) has been reported ~\cite{DESI2026}.  

There are several observational tests of distance duality from X-ray and Sunyaev--Zel'dovich observations of galaxy clusters~\cite{Uzan2004}, strong gravitational lenses~\cite{Liao2016}, and compact radio quasars~\cite{Liu2023}. Gravitational-wave standard sirens offer a further way to distinguish electromagnetic attenuation from changes in gravitational-wave propagation~\cite{Hogg2020}. An earlier  comparison of SNe~Ia and BAO,  obtained $\tau(0.35)-\tau(0.20)<0.13$ at $95\%$ confidence for nonnegative differential opacity ~\cite{More2009}. 

Transverse BAO measurements allow a direct comparison of $D_M/r_d$
with relative SN~Ia luminosity distances~\cite{Wang2025,Das2026}.
The two-redshift approach \cite{More2009, Das2026},  uses a pivot redshift $z_\ast=0.706$, corresponding to
the effective redshift of the DESI LRG2 sample. By considering
the ratio $\eta(z)/\eta(z_\ast)$, the dependence
on the absolute normalization of $\eta$ is eliminated, thereby removing the uncertainties associated with the sound horizon $r_d$ and the redshift-independent standardized SN~Ia absolute magnitude
$M_B$~\cite{Renzi2022,Melchiorri2026}. This approach allows one
to probe the redshift evolution of departures from distance
duality independently of the absolute distance calibrations.
Combining DESI DR2 transverse BAO measurements with several
SN~Ia compilations, including \mbox{Pantheon+}~\cite{Brout2022}
and Union3~\cite{Rubin2025}, no statistically
significant redshift dependence of $\eta$ was found. Studies incorporating cosmic chronometers have likewise found no significant evidence for cosmic opacity~\cite{Zhang2026,Jiang2026}.

Assuming distance duality, Blake \textit{et al.}~\cite{Blake2011}
combined WiggleZ AP measurements with SNe~Ia to reconstruct
the relative expansion rate over $0.1<z<0.9$. Additionally
assuming spatially flat FLRW geometry, Dinda \textit{et al.}~
\cite{Dinda2025} found a discrepancy exceeding $3\sigma$
near $z=1$ between $F(z)$ inferred from DES-Y5 and DESI DR2
BAO. The recalibrated DES-Dovekie sample~\cite{Popovic2026}
subsequently brought the two estimates into agreement at
approximately the $1\sigma$ level~\cite{Dinda2026}.

These considerations have direct implications for the
interpretation of the recent evidence for evolving dark
energy. Joint analyses of DESI DR2 BAO, CMB, and SN~Ia
data show that the statistical preference for a
time-dependent dark energy equation of state over
$\Lambda$CDM depends on the choice of supernova
compilation~\cite{DESI2025,Popovic2026}. Furthermore,
allowing for departures from distance duality increases
the uncertainties in the dark energy equation-of-state
parameters by $30$--$50\%$ relative to analyses that
assume $\eta(z)=1$~\cite{Dhawan2026}. These findings
highlight the importance of establishing the consistency
of geometric and luminosity distance measurements when
interpreting evidence for dynamical dark energy.

The AP and Etherington tests probe complementary aspects
of the distance--redshift relation. A change in the
expansion history can alter $F(z)$ while preserving
$\eta(z)=1$, whereas photon attenuation can increase the
inferred luminosity distance without affecting the
underlying geometry. However, these effects are degenerate
when the AP ratio and SN~Ia fluxes alone are used to
infer the expansion rate. Defining
$S(z)\equiv D_L(z)/(1+z)=\eta(z)D_M(z)$ and eliminating
$D_M(z)$, we obtain
\begin{equation}
    \frac{cF(z)}{S(z)}
    =\frac{c(1+z)F(z)}{D_L(z)}
    =\frac{H(z)}{\eta(z)}.
\end{equation}
Thus, a redshift-dependent departure from distance
duality can mimic a modification of the expansion
history inferred under the assumption of cosmic
transparency.

A further degeneracy arises when predicting the AP
parameter from the shape of the SN~Ia Hubble diagram.
Differentiating $S(z)$ with respect to redshift yields
\begin{equation}
    \frac{S'}{S}-\frac{1}{F}
    =\frac{\eta'}{\eta}
    +\frac{1}{F}\left(\frac{D_M'}{D_H}-1\right),
    \label{eq:apdd_split}
\end{equation}
where a prime denotes differentiation with respect to
$z$. The first term on the right quantifies the evolution
of the distance-duality ratio and reduces to $\tau'/2$
for photon attenuation alone. The second term vanishes
in spatially flat FLRW geometry, where
$D_M'=D_H$~\cite{Clarkson2008}. Consequently, a mismatch
between the BAO measurement of $F$ and the SN~Ia
prediction $S/S'$ may arise from either contribution,
while agreement may conceal compensating departures.

These degeneracies motivate a joint analysis retaining
the individual transverse and radial BAO measurements.
While their ratio determines $F(z)$,  the transverse
distance, combined with relative SN~Ia luminosity
distances, independently constrains the evolution of
$\eta(z)$.
Since $D_M$ enters the two observables with opposite
powers, an overestimate of $D_M$ simultaneously raises
$F$ and lowers $\eta$. Accounting for their covariance
is therefore essential to interpreting any correlated
departures from the respective null hypotheses $\ln F=0,~ \ln \eta =0$.

In this work, we introduce the Alcock--Paczy\'nski--Etherington
(APE) test, a joint cosmological test that probes the
redshift evolution of the AP distortion and the Etherington
distance-duality ratio using anisotropic BAO \cite{DESI2025} and SN~Ia observations \cite{Popovic2026}.
Our first objective is to formulate a differential AP test.
Since $F$ evolves even in the fiducial cosmology, we
are interested in the redshift evolution of the departure from
its fiducial prediction. Two cosmologies with different expansion
histories can yield identical values of $F$ at a given
redshift, owing to compensating changes in $H$ and $D_M$. Such
a cancellation need not persist over an extended redshift range,
since $H$ probes the instantaneous expansion rate and $D_M$
depends on the integrated expansion history~\cite{Li2016,Blake2011}.
Motivated by the two-redshift approach adopted in tests of cosmic
transparency~\cite{More2009,Das2026}, we introduce a common pivot
redshift $z_\ast$ and define the two complementary logarithmic
diagnostics that constitute the APE test,
\begin{equation}
 \mathcal{Q}(z,z_\ast)
 =\ln\frac{\mathcal{A}(z)}{\mathcal{A}(z_\ast)},\qquad
 \mathcal{E}(z,z_\ast)
 =\ln\frac{\eta(z)}{\eta(z_\ast)},
\end{equation}
where $\mathcal{A}(z)=F(z)/F^{\rm fid}(z)$.

Normalizing each observable to its value at the pivot redshift
$z_\ast$ allows us to probe the redshift evolution of the AP
distortion and the distance-duality ratio independently of their
absolute normalizations.

An important distinction between the APE test and earlier
consistency tests \cite{Dinda2025,Dinda2026} lies in the physical questions addressed by
the joint analysis. A consistency between independent
reconstructions of $F$ from BAO and SN~Ia observations can be satisfied for an arbitrary expansion history, provided distance duality and the spatially
flat FLRW distance relation hold. Consequently, the two
reconstructions may agree even when the expansion history
differs significantly from the fiducial prediction. The joint APE
test allows us to investigate precisely this possibility and
to determine whether departures from the fiducial AP evolution
are accompanied by a redshift-dependent departure from the
Etherington relation.

A central feature of the proposed  APE test is the common reconstruction
of the transverse comoving distance $D_M$, which connects the
two diagnostics. The transverse BAO measurements are combined
with radial BAO measurements to constrain $\mathcal{Q}$ and
with relative SN~Ia luminosity distances to constrain
$\mathcal{E}$. Their shared dependence on $D_M$ introduces
a covariance between the two diagnostics, which we explicitly
incorporate in our joint analysis. Both statistics are independent
of the absolute calibrations of $r_d$ and $M_B$ (SN absolute magnitude) and can be
constructed without numerical differentiation or imposing the
spatially flat FLRW distance relation.
Further, in our approach the reconstruction of the combination $\mathcal{Q}+\mathcal{E}$
eliminates the explicit dependence on the transverse BAO distance
providing an additional consistency check between
radial BAO and SN~Ia observations.

We adopt a nonparametric Gaussian process (GP)
regression framework~\cite{Rasmussen_2005_GP_ML,Holsclaw_2011_GPR,Seikel2012,Velazquez_mukherjee_GPR_2024} to reconstruct the
relevant observables at common redshifts without adopting any specific model dependence on redshift. This is particularly
useful when the magnitude, sign, and redshift dependence of
possible departures are unknown \textit{a priori}. We also
determine the parameters of the fiducial cosmology from the
same observational data used in the GP reconstruction,
accounting for the resulting statistical dependence between
the fitted fiducial prediction and the reconstructed AP signal.
The APE test thus provides a unified, data-driven framework
for simultaneously investigating residual departures from the AP evolution predicted by the best-fitting fiducial cosmology and departures from the Etherington distance-duality relation, without imposing a specific cosmological expansion history on the reconstruction.

In the next section, we describe the BAO and SN data used in our work. 
Following that, we first investigate the reconstruction of the differential AP statistic $\mathcal{Q}$ using BAO distance measurements alone. In the subsequent section, we extend our analysis to the joint reconstruction of $\mathcal{Q}$ and the differential Etherington statistic $\mathcal{E}$ using a combination of BAO and SN~Ia data.

\section{Data}
In this section, we discuss the BAO and SN data that we have used in our analysis.

To perform the differential AP test, we use the baryon acoustic oscillation (BAO) measurements from the DESI (DR2) \cite{DESI2025} survey. The DESI DR2 BAO dataset provides measurements of the cosmic expansion history through the transverse comoving distance $D_M(z)/r_d$ and the Hubble distance $D_H(z)/r_d$, where $D_H(z)=c/H(z)$ and $r_d$ denotes the comoving sound horizon at the baryon drag epoch. These observations correspond to the anisotropic BAO measurements from the LRG1, LRG2, LRG3+ELG1, ELG2, QSO, and Ly$\alpha$ samples at effective redshifts of $0.510$, $0.706$, $0.934$, $1.321$, $1.484$, and $2.330$, respectively. We use the corresponding covariance information to account for the correlations between the transverse and radial BAO measurements.

In addition to above discussed DESI DR2 BAO measurements, we use the Type Ia supernova (SN Ia) distance moduli from the DES-Dovekie compilation \cite{Popovic2026} with its covariance information to perform the joint AP and Ethrington (APE) test.

\section{The differential Alcock--Paczy\'nski (AP) test} 
Consider  a spherical feature in real space at redshift $z$ that subtends an angle $\Delta\theta$ and spans a redshift  interval $\Delta z$. 
For small intervals, its true transverse and radial comoving sizes are $s_\perp=D_M(z)\Delta\theta$ and $s_\parallel=D_H(z)\Delta z$, respectively. Here $D_M=(1+z)D_A$ is the transverse comoving distance, $D_A$ is the angular-diameter distance, and $D_H=c/H$ is the Hubble distance, with $H$ being the expansion rate. Consequently, in terms of the  standard AP parameter $F(z) = D_M(z) H(z)/c$ we have 
\be
\frac {s_\perp}{s_\parallel}
= F(z)\frac{\Delta\theta}{\Delta z}.
\ee 
Thus, the AP test probes the geometry of the Universe through the combination $D_M(z)H(z)$.
 For a fiducial cosmological model, characterized  by the parameter vector \(\boldsymbol{\theta}_{\rm fid}\), the corresponding ratio is
\begin{equation}
F_{\rm fid}(z;\boldsymbol{\theta}_{\rm fid})
=\frac{D_M^{\rm fid}(z;\boldsymbol{\theta}_{\rm fid}) H^{\rm fid}(z;\boldsymbol{\theta}_{\rm fid})}
{c}.
\end{equation}
In a conventional clustering analysis, the measured anisotropy is interpreted relative to an assumed fiducial cosmology.
The  transverse comoving-distance measurements \(D_M(z)\) and Hubble-distance measurements \(D_H(z)\) are the direct observables in BAO studies. 
To assess the consistency of the observed distance-ratio evolution with a specified fiducial cosmological model, the standard AP test investigates the ratio $F(z)/ F_{\rm fid}(z;\boldsymbol{\theta}_{\rm fid})$. 

Instead of focusing on this ratio at a given redshift, we are interested in comparing the ratio at two redshifts. We compare the distance ratio $F/F_{\rm fid}$ at \(z\) with its value at a pivot redshift \(z_\ast\). This allows us to focus on the relative evolution of the ratio rather than its absolute normalization. We define the ratio
\begin{equation}
\mathcal{A}(z,z_\ast)=
\frac{F(z)}{F(z_\ast)}
\frac{F_{\rm fid}(z_\ast;\boldsymbol{\theta}_{\rm fid})}
{F_{\rm fid}(z;\boldsymbol{\theta}_{\rm fid})}.
\end{equation}
This quantity compares the relative evolution of the distance ratio inferred from the observations with that predicted by the fiducial cosmology.
For convenience, we express this in a logarithmic form by defining the differential AP diagnostic  $\mathcal{Q}(z,z_\ast)
\equiv \ln \mathcal{A}(z,z_\ast)$ as 
\begin{equation}
	\mathcal{Q}(z,z_\ast)
	=s(z)-s(z_\ast)+t(z_\ast;\boldsymbol{\theta}_{\rm fid})-t(z;\boldsymbol{\theta}_{\rm fid}),
    \label{Eq: Q_z_zstar}
\end{equation}
where we adopt the following notation: 
\begin{eqnarray} 
s(z)&=&\ln F(z);\quad s_{\ast}=s(z_\ast)=\ln F(z_\ast); \\
t(z)&=&\ln F_{\rm fid}(z;\boldsymbol{\theta}_{\rm fid});~~ t_{\ast}=t(z_\ast)=\ln F_{\rm fid}(z_\ast;\boldsymbol{\theta}_{\rm fid}).
\nonumber 
\end{eqnarray} 

Unlike the conventional Alcock–Paczy\'nski test, which probes the transverse-to-radial distance ratio at individual redshifts, our pivot-normalized differential test examines its relative evolution with redshift. By comparing the observed and model-predicted AP functions relative to an arbitrary pivot redshift \(z_\ast\), it isolates departures in the redshift dependence of the cosmological geometry. The proposed diagnostic does not depend on the absolute Hubble scale \(H_0\), provided the expansion history can be written as \(H(z)=H_0E(z)\). Further, it is also insensitive to any redshift-independent multiplicative discrepancy between $F(z)$ and $F_{\rm fid}(z)$.
The logarithmic form converts ratios into differences, facilitating the subsequent construction of the data vector and its covariance matrix.
Under the null hypothesis that the observed distance-ratio evolution is consistent with the fiducial cosmological model, we expect a null criterion
$\mathcal{Q}(z,z_\ast)=0$. 
Thus, departures of $\mathcal{Q}(z,z_\ast)$ from zero quantify
deviations in the relative redshift evolution of the AP parameter
from that predicted by the fiducial cosmology.

The implementation of the differential AP test requires the
reconstruction of $\mathcal{Q}(z,z_\ast)$ from BAO observations.
Although BAO measurements are available at a discrete set of $N$ redshifts, the pivot redshift $z_\ast$ need not coincide with any of the observed redshifts. Furthermore, we wish to reconstruct $\mathcal{Q}(z,z_\ast)$ at arbitrary redshifts within the range spanned by the observations. We therefore adopt a nonparametric approach based on Gaussian process (GP) regression to jointly
reconstruct $s(z)$ and $s_\ast\equiv s(z_\ast)$, together with
their covariance. The corresponding fiducial quantities $t(z)$
and $t_\ast\equiv t(z_\ast)$ are evaluated parametrically by
fitting the fiducial cosmological model to the same BAO data.
This separation allows us to reconstruct the observed evolution
of the AP parameter without imposing the redshift dependence
predicted by the fiducial cosmology.
An important statistical consideration arises from the fact that
both the nonparametric reconstruction (of $s$ and $s_{\ast}$) and the parametric estimation
of the fiducial quantities ($t$ and $t_{\ast}$)  rely on the same set of observations.
Consequently, the estimates of $s$ and $t$ are statistically
correlated, and their cross-covariance must be accounted for in
determining the uncertainty in $\mathcal{Q}(z,z_\ast)$.

In the next section, we describe the GP reconstruction of $s(z)$
and $s_\ast$ from the BAO data. In the subsequent section, we
outline our procedure for estimating the fiducial quantities
$t(z)$ and $t_\ast$ and incorporating their statistical
dependence on the GP reconstruction into the final inference
of $\mathcal{Q}(z,z_\ast)$.

\subsection{Gaussian Process Reconstruction of $s(z)$}
Let the measured BAO distance observables be represented by a $2N$ dimensional data vector $\mathbf{d}$, corresponding to the measurements at $N$ redshifts $\{ z_i\} _{i =1}^N$
\begin{equation}
\mathbf{d}=
\begin{pmatrix}
	X_1&\cdots&X_N&Y_1&\cdots&Y_N
\end{pmatrix}^{T},
\end{equation}
where $X_i=D_M(z_i)/r_d$ and $Y_i=D_H(z_i)/r_d$. We introduce the corresponding logarithmic observables $x_i=\ln X_i {\,\rm and \,}$ and $y_i=\ln Y_i$. The transformed data vector is written as 
\begin{equation}
\mathbf{u}=
\begin{pmatrix}
	x_1&\cdots&x_N&y_1&\cdots&y_N
\end{pmatrix}^{T}.
\label{EQ: Log_transformed_data_vector_u}
\end{equation}
The transformation from the measured distances to their logarithms also requires the corresponding transformation of the observational uncertainties. Let \(\mathbf{C}_{\rm BAO}\) denote the observational covariance matrix of the original distance measurements. The  transformed covariance of the logarithmic data vector is
\begin{eqnarray}
    \mathbf{C}_{u}&=&
    \mathbf{J}\mathbf{C}_{\rm BAO}\mathbf{J}^{T}, ~~~{\rm with} ~~\nonumber \\
   \mathbf{J}&=&
    \operatorname{diag}\left(
    {X_1}^{-1},..,{X_N}^{-1},
    {Y_1}^{-1},..,{Y_N}^{-1}
    \right). 
\end{eqnarray}
This transformation accounts for the rescaling of the uncertainties under the logarithmic transformation. 
The logarithmic distance-ratio $s = \ln F$ is represented by a vector \begin{equation}
\mathbf{s}=
\begin{pmatrix}
	s_1&\cdots&s_N
\end{pmatrix}^{T},
\qquad s_i=x_i-y_i.
\end{equation}
This vector collects the distance-ratio information $s_i=\ln F(z_i)$ at all \(N\) observed redshifts into a single quantity. Using the definition of the log transformed data vector $\mathbf{u}$ in (\ref{EQ: Log_transformed_data_vector_u}) 
we have
\be
\mathbf{s}= \mathbf{B}_{\rm N} \mathbf{u}, ~~{ \rm with} ~~ \mathbf{B}_{\rm N}=
	\begin{pmatrix}
		\mathbf{I}_N & -\mathbf{I}_N
	\end{pmatrix}
\ee
where \(\mathbf{I}_N\) is the \((N\times N)\) identity matrix. This $2N \times N$ dimensional matrix $\mathbf{B}_{\rm N} $ implements the required difference $s = x-y$ for each redshift. The corresponding covariance matrix for $\mathbf{s}$ is obtained by transforming $ \mathbf{C}_{u}$ as
\begin{equation}
	\mathbf{C}_s=\mathbf{B}_{\rm N} \mathbf{C}_u\mathbf{B}_{\rm N}^{T}.
\end{equation}

We employ Gaussian processes (GPs) to 
reconstruct the logarithmic observables $x(z)=\ln D_M(z)$ and 
$y(z)=\ln D_H(z)$. We model these two logarithmic observables as independent GPs:
\begin{equation}
x(z)\sim\mathcal{GP}\!\left[
m_x(z),k_x(z,z';\boldsymbol{\phi}_x)
\right],
\end{equation}
\begin{equation}
y(z)\sim\mathcal{GP}\!\left[
m_y(z),k_y(z,z';\boldsymbol{\phi}_y)
\right],
\end{equation}
where $m_x(z)$ and $m_y(z)$ are the respective mean functions, and 
$k_x$ and $k_y$ are the covariance kernels. 

The $(2N\times1)$ dimensional GP prior mean vector corresponding to the observed logarithmic data vector \(\mathbf{u}\) is written as 
\begin{equation}
    \mathbf{m}_u=
    \begin{pmatrix}
        m_x(z_1) & .. & m_x(z_N) &
        m_y(z_1) & .. & m_y(z_N)
    \end{pmatrix}^{T}.
\end{equation}
The mean functions of $x(z)$ and $y(z)$ are set to
constants $m_x$ and $m_y$, respectively, which are fixed to the empirical means of the corresponding transformed BAO measurements,
\begin{equation}
    m_x=\frac{1}{N}\sum_{i=1}^{N}x_i,
    \qquad
    m_y=\frac{1}{N}\sum_{i=1}^{N}y_i.
    \label{Eq.BAO_train_mx_my_mean_functions}
\end{equation}

The kernel functions quantify the correlations between the reconstructed values at different redshifts, while their hyperparameters control the amplitude and characteristic correlation scale of the reconstructions. For the  kernel functions considered here, the hyperparameters are denoted by
\begin{equation}
\boldsymbol{\phi}_x=(\sigma_x,\ell_x),
\qquad
\boldsymbol{\phi}_y=(\sigma_y,\ell_y).
\end{equation}
Assuming that the two GPs are independent a priori, their joint 
prior covariance matrix at the observed redshifts has a block-diagonal form with two $N \times N$ blocks defined as
\begin{equation}
\mathbf{K}_{uu}=
\begin{pmatrix}
	\mathbf{K}_{x}(\phi_x)&\mathbf{0}\\
	\mathbf{0}&\mathbf{K}_{y}(\phi_y)
\end{pmatrix}_{(2N\times2N)}.
\end{equation}
The individual kernel matrices are evaluated at the observed 
redshifts according to
\begin{equation}
(\mathbf{K}_x)_{ij}=k_x(z_i,z_j),
\qquad
(\mathbf{K}_y)_{ij}=k_y(z_i,z_j).
\end{equation}
Here, the subscript $u$ denotes the training redshifts (observed
redshifts). The indices $i,j$ runs from $1$ to $N$. We adopt the squared exponential (RBF) kernel for both components,
\begin{equation}
    k_\alpha(z,z')=\sigma_\alpha^2\exp\!\left[-\frac{(z-z')^2}{2\ell_\alpha^2}\right],
    \qquad \alpha\in\{x,y\},
\end{equation}
where $\sigma_\alpha$ and $\ell_\alpha$ denote the kernel amplitude and correlation length, respectively.

Although the GPs defined on $x(z)$ and $y(z)$ are 
independent {\textit {a priori}}, the correlations between the observed logarithmic distance measurements are retained through their observational covariance matrix.
Combining the GP prior covariance $\mathbf{K}_{uu}$ with the 
observational covariance $\mathbf{C}_u$, we obtain the total 
covariance matrix
\begin{equation}
\boldsymbol{\Sigma}_{uu}=\mathbf{K}_{uu}+\mathbf{C}_u.
\label{Eq: Sigma_uu}
\end{equation}
This matrix incorporates both the correlations prescribed by the GP kernels and the uncertainties in the transformed logarithmic BAO measurements. It enters the conditional GP distribution and determines how the observed data constrain the reconstruction at an arbitrary prediction redshift.

Consequently, the marginal distribution of the observed logarithmic data vector, after accounting for both the GP prior covariance and the observational uncertainties, is given by
\begin{equation}
\mathbf{u}\sim\mathcal{N}\!\left(\mathbf{m}_u,\boldsymbol{\Sigma}_{uu}\right).
\end{equation}
This distribution provides the basis for conditioning the GPs on the observed BAO measurements and obtaining the posterior predictive distribution over the reconstruction grid.

We denote the reconstruction-grid redshifts by
$\{z_{r,a}\}_{a=1}^{R}$, where $R$ is the number of points on the
reconstruction grid. We define the ${(2R\times1)}$ dimensional  GP vector
\begin{equation}
    \mathbf{u}_r=
    \begin{pmatrix}
        x(z_{r,1}) & .. & x(z_{r,R}) &
        y(z_{r,1}) & .. & y(z_{r,R})
    \end{pmatrix}^{T}.
\end{equation}
The corresponding ${(2R\times1)}$ dimensional mean vector is
\begin{equation}
    \mathbf{m}_r=
    \begin{pmatrix}
        m_x(z_{r,1}) & .. & m_x(z_{r,R}) &
        m_y(z_{r,1}) & .. & m_y(z_{r,R})
    \end{pmatrix}^{T}.
\end{equation}
We use the same constant mean function as $m_x$ and $m_y$ given in Eq.~\eqref{Eq.BAO_train_mx_my_mean_functions}.

The covariance between the training data $\mathbf{u}$ and the latent GP values on the reconstruction grid $\mathbf{u_r}$ is described by
\begin{equation}
\mathbf{K}_{ur}=
\begin{pmatrix}
 \mathbf{K}_{ur,x}&\mathbf{0}\\
 \mathbf{0}&\mathbf{K}_{ur,y}
\end{pmatrix}_{(2N\times2R)},
\end{equation}
where $\mathbf{K}_{ur,x}$ and $\mathbf{K}_{ur,y}$ are $(N\times R)$ matrices with entries
\begin{equation}
(\mathbf{K}_{ur,x})_{ia}=k_x(z_i,z_{r,a}),
~
(\mathbf{K}_{ur,y})_{ia}=k_y(z_i,z_{r,a}).
\end{equation}
The observational noise is assumed to be independent of the latent GP functions, so these cross-covariances are unchanged when the training data include observational noise.
Since the two GPs are assumed to be independent a priori, their prior cross-covariance is zero. The prior covariance matrix of the latent GP values on the reconstruction grid is
\begin{equation}
\mathbf{K}_{rr}=
\begin{pmatrix}
 \mathbf{K}_{rr,x}&\mathbf{0}\\
 \mathbf{0}&\mathbf{K}_{rr,y}
\end{pmatrix}_{(2R\times2R)},
\end{equation}
where the $(R\times R)$ kernel matrices have entries
\begin{equation}
(\mathbf{K}_{rr,x})_{ab}=k_x(z_{r,a},z_{r,b}),
~
(\mathbf{K}_{rr,y})_{ab}=k_y(z_{r,a},z_{r,b}).
\end{equation}
where indices $a,b$ runs from $1$ to $R$.

To establish the joint statistical description of the observed data and the latent GP values on the reconstruction grid, we consider the joint Gaussian distribution of $\mathbf{u}$ and $\mathbf{u}_r$:
\begin{equation}
\begin{pmatrix}
 \mathbf{u}\\
 \mathbf{u}_r
\end{pmatrix}
\sim
\mathcal{N}\!\left[
\begin{pmatrix}
 \mathbf{m}_u\\
 \mathbf{m}_r
\end{pmatrix},
\begin{pmatrix}
 \boldsymbol{\Sigma}_{uu\,(2N\times2N)}&\mathbf{K}_{ur\,(2N\times2R)}\\
 \mathbf{K}_{ru\,(2R\times2N)}&\mathbf{K}_{rr\,(2R\times2R)}
\end{pmatrix}
\right],
\end{equation}
where $\mathbf{K}_{ru}=\mathbf{K}_{ur}^{T}$. Conditioning on the observed data yields the posterior predictive mean and covariance over the grid:
\begin{equation}
\overline{\mathbf{u}}_r
=\mathbf{m}_r+\mathbf{K}_{ru}\boldsymbol{\Sigma}_{uu}^{-1}(\mathbf{u}-\mathbf{m}_u),
\end{equation}
and
\begin{equation}
\overline{\boldsymbol{\Sigma}}_{rr}
=\mathbf{K}_{rr}-\mathbf{K}_{ru}\boldsymbol{\Sigma}_{uu}^{-1}\mathbf{K}_{ur}.
\end{equation}
Here, $\overline{\mathbf{u}}_r$ has dimension $(2R\times1)$ and $\overline{\boldsymbol{\Sigma}}_{rr}$ has dimension $(2R\times2R)$. Although the two GPs are independent a priori, their posterior predictive covariance need not be block diagonal because correlations between the observed logarithmic measurements are retained in $\mathbf{C}_u$.

For a fixed set of GP hyperparameters
$\boldsymbol{\phi}=(\sigma_x,\ell_x,\sigma_y,\ell_y)$,
the posterior mean and covariance of $s(z)=x(z)-y(z)$ on
the reconstruction grid are
\begin{align}
 \overline{\mathbf{s}}_r
 &=\mathbf{B}_R\,\overline{\mathbf{u}}_r,\\
 \overline{\boldsymbol{\Sigma}}_{rr,s}
 &=\mathbf{B}_R\,\overline{\boldsymbol{\Sigma}}_{rr}\,
   \mathbf{B}_R^{T},
\end{align}
where $\mathbf{B}_R=(\mathbf{I}_R\;-\mathbf{I}_R)$ has
dimensions $R\times 2R$. The corresponding matrix at the
observed redshifts is $\mathbf{B}_{\rm N}$.
The vector $\overline{\mathbf{s}}_r$ has $R$ components and
$\overline{\boldsymbol{\Sigma}}_{rr,s}$ is an $R\times R$ matrix.
The latter retains the posterior cross-covariance between
$x$ and $y$ induced by the correlated BAO measurement errors.

We include the pivot $z_\ast$ in the reconstruction grid and
denote its index by $p$, so that $z_\ast=z_{r,p}$. The pivot
mean, variance and covariance with $s(z_{r,a})$ are
\begin{align}
 \overline{s}_\ast
 &= (\overline{\mathbf{s}}_r)_p,\\
 \overline{\Sigma}_{s,\ast\ast}
 &= (\overline{\boldsymbol{\Sigma}}_{rr,s})_{pp},\\
 \overline{\Sigma}_{s,a\ast}
 &= (\overline{\boldsymbol{\Sigma}}_{rr,s})_{ap}.
\end{align}
These expressions apply even when $z_\ast$ does not coincide
with an observed BAO redshift.

We constrain the GP hyperparameters using the joint marginal
likelihood of the $2N$ observed logarithmic BAO distances.
After marginalizing over the latent GP values at the observed
redshifts, we obtain
\begin{align}
 \ln\mathcal{L}(\boldsymbol{\phi})
 &= -\frac{1}{2}\Bigl[
  (\mathbf{u}-\mathbf{m}_u)^T
  \boldsymbol{\Sigma}_{uu}^{-1}
  (\mathbf{u}-\mathbf{m}_u) \notag\\
 &\hspace{3.4em}
  +\ln\det\boldsymbol{\Sigma}_{uu}
  +2N\ln(2\pi)\Bigr],
 \label{eq:bao_gp_loglike}
\end{align}
where $\boldsymbol{\Sigma}_{uu}$ is defined in Eq.~\ref{Eq: Sigma_uu}. Here $\mathbf{m}_u$ is the GP prior mean evaluated at the observed redshifts. The full observational covariance
$\mathbf{C}_u$ includes the correlations between the transverse and radial BAO measurements. 
This likelihood is independent of the reconstruction grid. 

We adopt independent uniform priors in the logarithms of the four positive hyperparameters and use the \texttt{emcee} ensemble sampler.
We use 16 walkers and 10,000 steps per walker, discard the
first 1,000 steps of each chain and retain every tenth sample thereafter.
For each retained MCMC sample of the GP hyperparameters $\boldsymbol{\phi}^{(k)}$, we evaluate the conditional posterior mean $\overline{\mathbf{s}}_r^{(k)}$ and
covariance $\overline{\boldsymbol{\Sigma}}_{rr,s}^{(k)}$
on the reconstruction grid, including the pivot redshift $z_\ast$. We thus obtain an ensemble of GP reconstructions of $s(z)$, each corresponding to a realization of the GP hyperparameters drawn from their posterior distribution.

We retain these individual reconstructions, together with their corresponding covariance matrices, for the subsequent reconstruction of the differential AP statistic $\mathcal{Q}(z,z_\ast)$. This procedure allows us to propagate the uncertainty in the GP hyperparameters and the correlations between $s(z)$ and $s(z_\ast)$ into the final reconstruction of $\mathcal{Q}(z,z_\ast)$.
In the following section, we describe how each of these GP reconstructions are combined with the corresponding parametric estimate $t(z)$ and the corresponding the fiducial $t_{\ast}$, accounting for their statistical dependence arising from the use of the same BAO observations.

\subsection{Parametric reconstruction of $t(z)$ and subsequent reconstruction of $\mathcal{Q}(z,z_\ast)$}

In the construction of the AP  diagnostic  $\mathcal{Q}(z, z_{\ast})$ as defined in Eq.~\eqref{Eq: Q_z_zstar}, the observational component $s(z)$ is reconstructed non-parametrically from the data, whereas the  counterpart $t(z)$  is specified by an underlying fiducial cosmological model.
In the last section we have seen how $s - s_{\ast}$ can be obtained using GP regression. In this section we shall focus on the parameter estimation of model parameters $\boldsymbol{\theta}_{\rm fid}$ and 
the reconstruction of for the fiducial $t(z, \boldsymbol{\theta}_{\rm fid})$ and $t_{\ast}(\boldsymbol{\theta}_{\rm fid})$ and thereby finally reconstruct $\cal{Q}$.

Throughout this analysis, we adopt the standard spatially flat $\Lambda$CDM cosmology as the reference fiducial model, whose expansion rate is given by 
\be 
H(z) = H_0 \sqrt{\Omega_{m0}(1+z)^3 + 1 -\Omega_{m0}}.
\label{Eq: Fiducial_cosmology_LCDM_model}
\ee 
Because the absolute Hubble constant $H_0$ cancels identically in the Alcock--Paczy\'{n}ski ratio, $t(z)$ depends uniquely on the present-day matter density parameter $\Omega_{m0}$. To evaluate $\mathcal{Q}(z, z_\ast)$ and rigorously propagate both the non-parametric Gaussian process reconstruction errors and the parametric $\Omega_{m0}$ posterior uncertainty, we implement two complementary numerical frameworks: the \textit{Sequential Ensemble method} and the \textit{Parallel Bootstrap method}, detailed in the following subsections.

\subsubsection*{Method 1: Sequential Ensemble method}

First, we draw a set of joint hyperparameter samples from the joint posterior $p(\boldsymbol{\phi}\mid\mathbf{s})$ of the  GP hyperparameters . For each selected $k^{\rm th}$ draw, we reconstruct the GP posterior mean of $s^{(k)}$ and the corresponding GP posterior covariance at each of the observed BAO redshifts. This gives us an ensemble of data realizations at each redshift. 
We then perform a separate flat $\Lambda$CDM fit for each of the members of this ensemble and estimate parameter $\Omega_{m0}$ using subsequent MCMC analysis.  
The $\Lambda$CDM posterior is sampled separately for each GP hyperparameter draw. 

For each conditional $\Lambda$CDM posterior obtained, we draw $\Omega_{m0}$ values and evaluate model $t(z)$. We also draw latent $s(z)$ functions from the corresponding GP posterior. We pair these draws and evaluate
\begin{equation}
\mathcal{Q}^{(k,j)}(z,z_*)=s^{(k)}(z)-s^{(k)}(z_*)
+t(z_*;\Omega_{m0}^{(k,j)})-t(z;\Omega_{m0}^{(k,j)}).
\end{equation}
We combine the resulting samples across the selected GP hyperparameter draws and report the sample mean and covariance of $\mathcal{Q}$. 
For the two-dimensional visualization, both $z$ and $z_*$ are evaluated on the same redshift grid, and the construction is repeated for each reference-redshift value. 
\subsubsection*{Method 2: Parallel Bootstrap method}

The second procedure retains the same GP hyperparameter analysis, but obtains the $\Lambda$CDM posterior through a covariance-perturbed realization of the measured BAO ratio. This ensures that the observational uncertainties and their associated correlations are consistently propagated into the reconstructed null statistic. 
In this bootstrap method, we generate a set of perturbed data vectors as
\begin{equation}
\mathbf{s}^{(a)}=\mathbf{s}_{\rm obs}+\mathbf{L}\boldsymbol{\xi}^{(a)},
~~ \mathbf{L}\mathbf{L}^{T}=\mathbf{C}_s,
~~ \boldsymbol{\xi}^{(a)}\sim\mathcal{N}(\mathbf{0},\mathbf{I}).
\end{equation}
Here, $L$ is obtained through the Cholesky decomposition of $\mathbf C_s$ \cite{Rasmussen_2005_GP_ML}. 
With each of these perturbed datesets, we perform GP reconstruction using MCMC analysis and estimate GP hyperparameter posterior, as described in earlier section. We also fit flat $\Lambda$CDM to the same perturbed dataset and estimate parameter $\Omega_{m0}$. This yields a posterior sample of GP hyperparameters and $\Lambda$CDM parameters obtained from the same perturbed data set.

For each GP hyperparameter sample, the GP posterior distribution of $s(z)$ is evaluated on the reconstruction grid and a latent function is drawn from its conditional mean and covariance. 
This yields a posterior sample of $\Omega_{m0}$ that is subsequently paired with GP hyperparameter draws. 
The resulting $\mathcal{Q}$ is obtained using the same definition in Eq:~\ref{Eq: Q_z_zstar}. We numerically aggregate these obtained from different data realizations  to obtain the mean and covariance of the reconstructed $\mathcal{Q}$ function.

The two methods differ in how the fiducial
$\Lambda$CDM parameters are estimated. In the sequential
ensemble method, we fit $\Lambda$CDM to the GP conditional
mean and covariance at the BAO redshifts for each
hyperparameter draw. In the parallel bootstrap method,
we fit both the GP and $\Lambda$CDM model to the same
perturbed realization of the observed data. In both
methods, we numerically construct an ensemble of
$\mathcal{Q}(z,z_\ast)$ curves by pairing the GP
realizations with the corresponding $\Omega_{m0}$
samples. The median and uncertainty bands are obtained
from the percentiles of the resulting ensemble.
We note that in both methods, we construct an ensemble of complete
realizations of $\mathcal{Q}(z,z_\ast)$ by numerically
pairing the GP realizations with the corresponding
samples of $\Omega_{m0}$. Each realization is evaluated
over the entire reconstruction grid, preserving the
correlations across redshifts and the common dependence
on the pivot. The reconstructed median and uncertainty
bands are subsequently obtained from the empirical
percentiles of the resulting ensemble.

\subsection{Results and discussion of the differential AP test}
\label{sec:AP_results}

\begin{figure*}[!ht]
    \centering
    \includegraphics[width=0.45\textwidth]{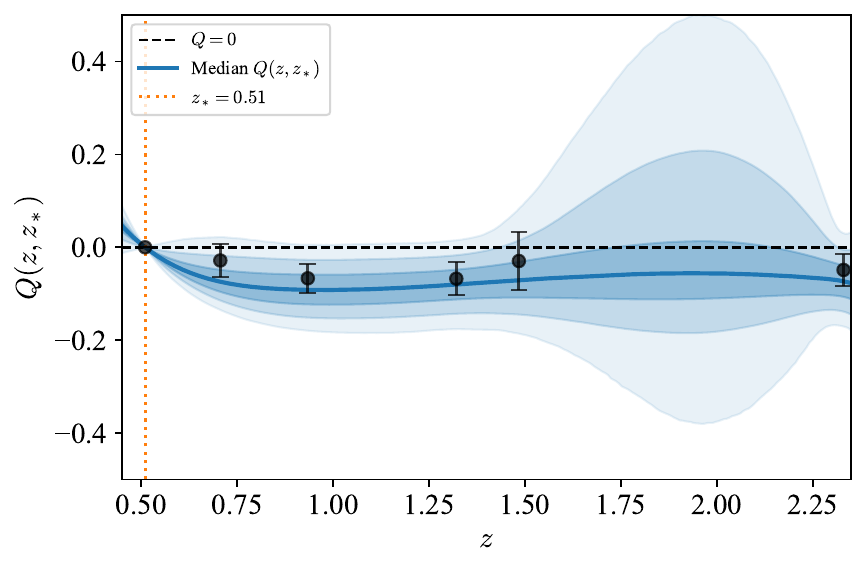}
    \includegraphics[width=0.45\textwidth]{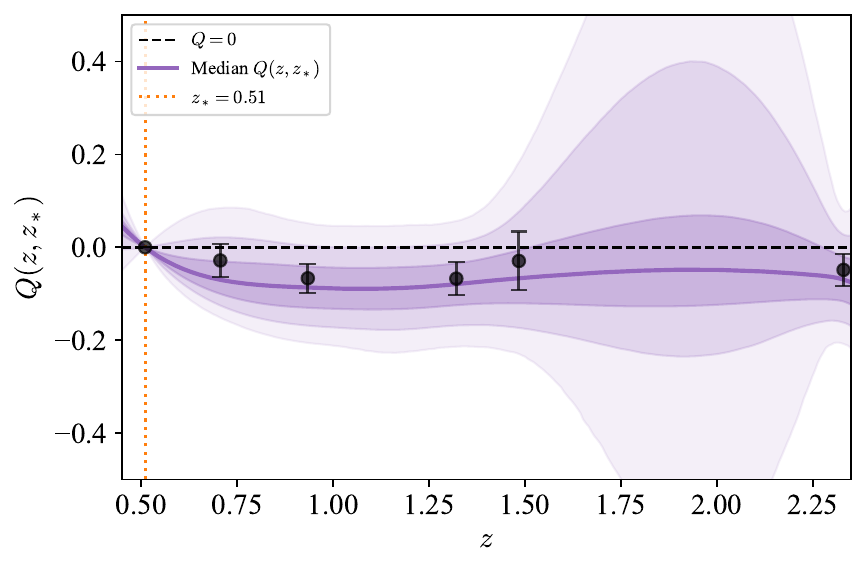}
    \caption{\justifying Differential AP statistic for $z_\ast=0.510$ reconstructed from the anisotropic DESI DR2 BAO measurements. The solid curves show the medians for the \textit{sequential ensemble} (blue, left) and \textit{parallel bootstrap} (purple, right) methods, while the shaded regions denote the $68\%$, $95\%$, and $99.7\%$  percentile intervals, from darkest to lightest, respectively. The error bars represent the values obtained directly from the BAO distance measurements and the fiducial $\Lambda$CDM fit.}
    \label{fig:Q_reconstruction}
\end{figure*}

Figure~\ref{fig:Q_reconstruction} shows the reconstruction
of the differential AP statistic $\mathcal{Q}(z,z_\ast)$
from the anisotropic DESI DR2 BAO measurements for a
fixed pivot redshift $z_\ast=0.510$, obtained using the
\textit{sequential ensemble} and \textit{parallel bootstrap} methods.
The null expectation $\mathcal{Q}=0$ corresponds to
an evolution of the AP parameter identical, up to a
redshift-independent multiplicative normalization, to
that predicted by the fiducial cosmology.

For the \textit{sequential ensemble} method, the reconstructed
median decreases with increasing redshift from
$\mathcal{Q}=0$ at the pivot, attaining a broad local
minimum of $\mathcal{Q}\simeq-0.092$ near $z\simeq1.0$.
This corresponds to a suppression of approximately
$8.8\%$ in the relative evolution of the AP parameter
between the pivot and this redshift, compared with the
fiducial prediction. The reconstructed median
subsequently increases, reaching a local maximum of
$\mathcal{Q}\simeq-0.055$ near $z\simeq1.92$, before
decreasing again.

The reconstruction obtained using the \textit{parallel bootstrap}
method exhibits qualitatively similar behaviour. The
median reaches a minimum of $\mathcal{Q}\simeq-0.089$
near $z\simeq1.1$, corresponding to a suppression of
approximately $8.5\%$ relative to the fiducial evolution,
and subsequently rises to a local maximum of
$\mathcal{Q}\simeq-0.048$ near $z\simeq1.95$.

The agreement between the median reconstructions indicates
that the broad features of the inferred relative AP
evolution are not particularly sensitive to the two
uncertainty-propagation procedures considered here.
The principal difference between the methods lies in
their reconstructed uncertainties. The \textit{parallel bootstrap}
method generally yields broader uncertainty intervals,
particularly at higher redshifts. At $z=1.0$, for example, the $1\sigma$ interval for $\mathcal{Q}$ widens from approximately $[-0.124,-0.059]$ in the sequential ensemble reconstruction to $[-0.132,-0.044]$ in the
\textit{parallel bootstrap} reconstruction.

Near the broad minimum, the magnitude of the departure
from the null expectation relative to the local posterior
width is approximately $2.8\sigma$ for the sequential
ensemble method and $2\sigma$ for the \textit{parallel bootstrap}
method. These estimates characterize the 
departures of the reconstructed statistic and should not
be interpreted as the global statistical significance
of a departure from the fiducial cosmology. Furthermore,
since both methods employ the same underlying BAO
measurements, their agreement does not constitute
independent evidence against the null hypothesis.

The reconstructed uncertainties broaden considerably
within the redshift interval between the quasar and
Ly$\alpha$ forest measurements at $z=1.484$ and
$z=2.330$, reflecting the relatively sparse observational
sampling in this region. Consequently, the reconstructed
high-redshift features are less tightly constrained
than those at intermediate redshifts. The reconstruction
outside $0.510\leq z\leq2.330$ constitutes an extrapolation
beyond the range of the anisotropic BAO measurements
and should therefore be interpreted with caution.

An important consideration in interpreting the
predominantly negative values of $\mathcal{Q}$ is its
definition relative to a chosen pivot. Introducing
the AP distortion relative to the fiducial cosmology,
\begin{equation}
    \mathcal{A}(z)\equiv
    \frac{F(z)}{F_{\rm fid}(z)},
    \label{eq:AP_distortion}
\end{equation}
the differential AP statistic can be expressed as
\begin{equation}
    \mathcal{Q}(z,z_\ast)
    =\ln\mathcal{A}(z)-\ln\mathcal{A}(z_\ast).
\end{equation}
Consequently, a negative value of $\mathcal{Q}$ implies
that the relative AP distortion at redshift $z$ is
smaller than that at the pivot, without necessarily
implying that the AP parameter itself is smaller than
its fiducial prediction.

For the best-fitting fiducial $\Lambda$CDM cosmology
with $\Omega_{m0}=0.3001$, the observed AP parameter
at $z_\ast=0.510$ exceeds the fiducial prediction by
approximately $5.2\%$. Although
$\mathcal{Q}(z_\ast,z_\ast)=0$ by construction,
the corresponding observed value of
$\ln\mathcal{A}(z_\ast)$ is therefore nonzero.
The vanishing of the differential AP statistic at the
pivot does not imply agreement between the observed
and fiducial AP parameters at that redshift.

The departure observed in Fig.~\ref{fig:Q_reconstruction}
should thus be interpreted as a discrepancy in the
relative redshift evolution of the AP parameter, rather
than as a direct measure of its absolute departure
from the fiducial prediction.

\subsection{Dependence on the choice of pivot redshift}
\label{sec:AP_pivot_dependence}

\begin{figure*}[t]
    \centering
    \includegraphics[width=0.85\textwidth]{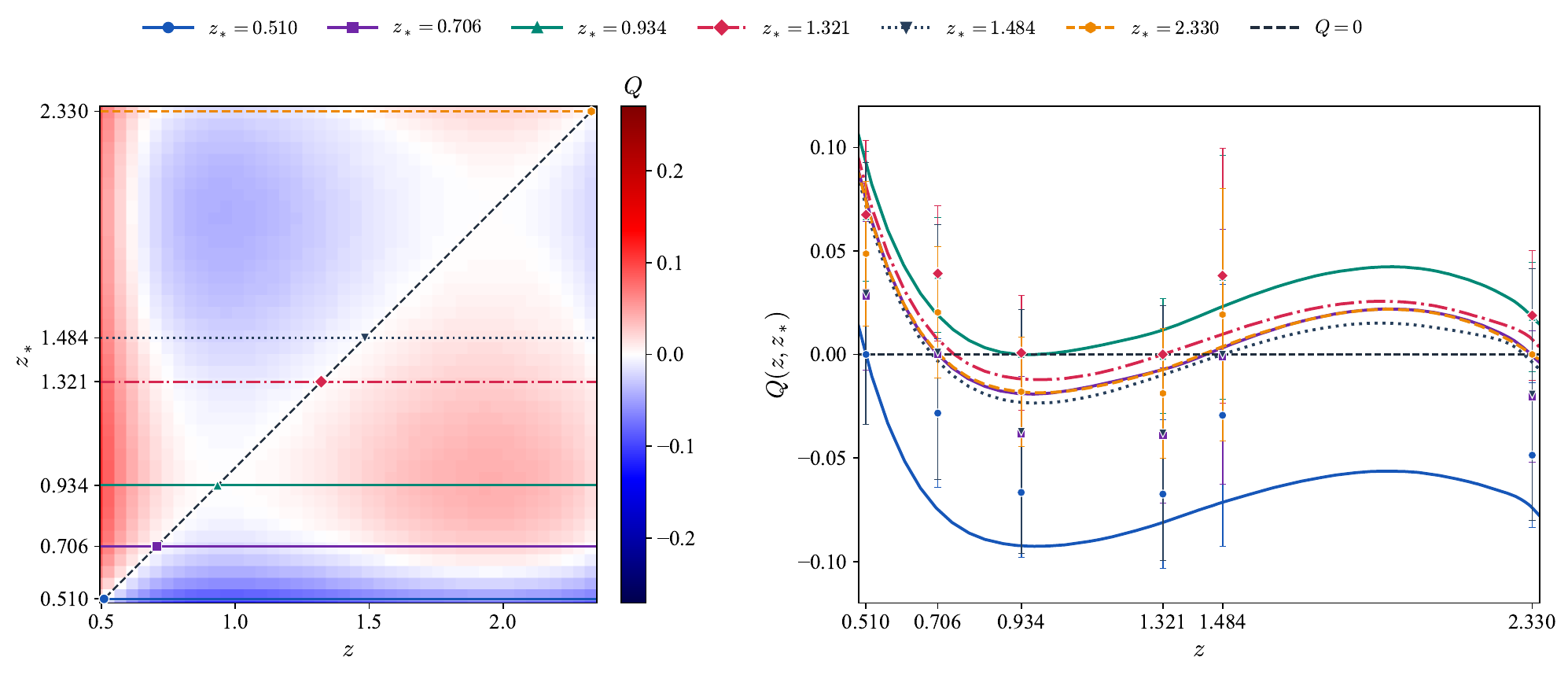}
    \includegraphics[width=0.85\textwidth]{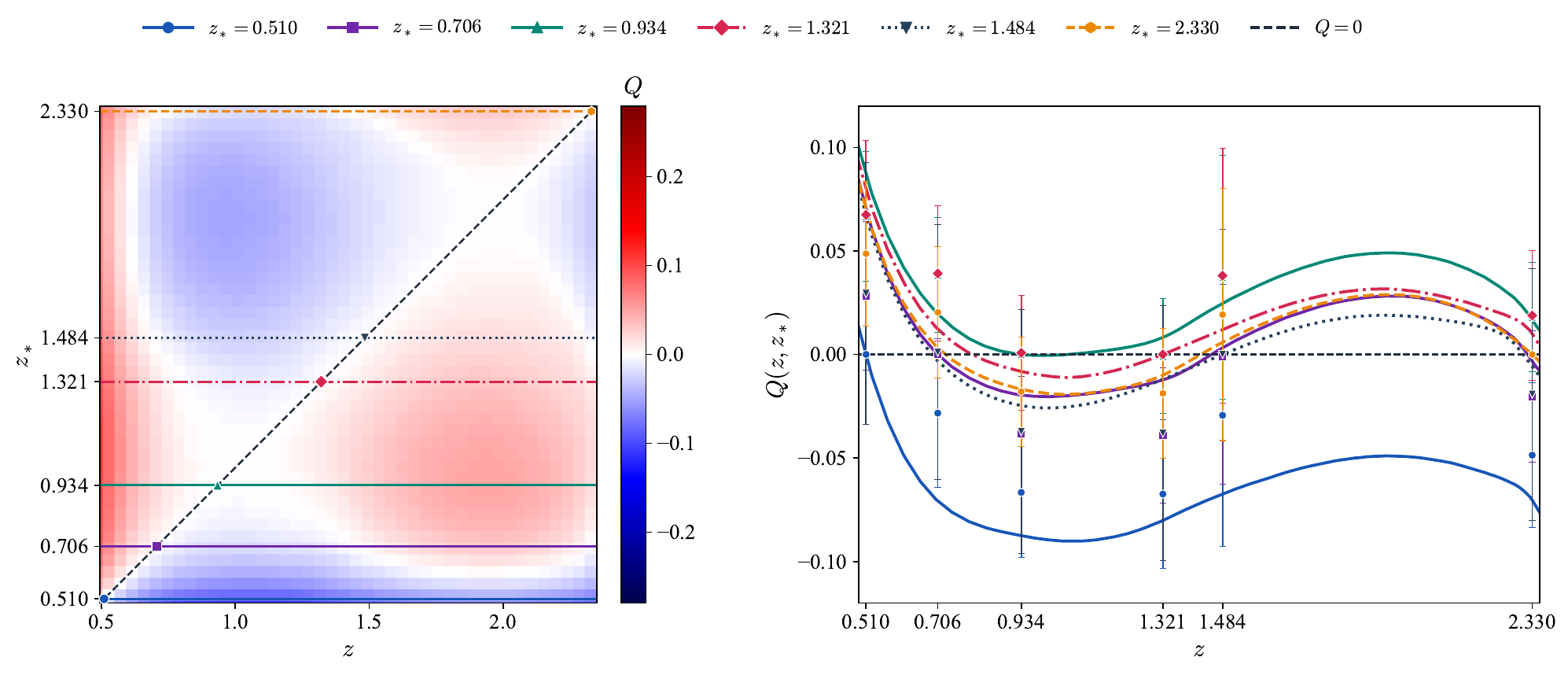}
    \caption{\justifying Reconstruction of the differential
    AP statistic $\mathcal{Q}(z,z_\ast)$ from the
    anisotropic DESI DR2 BAO measurements using the
    \textit{sequential ensemble} (upper panels) and parallel bootstrap (lower panels) methods. For each method, the left panel shows the reconstructed statistic in the $(z,z_\ast)$ plane. The dashed diagonal corresponds to $z=z_\ast$, along which $\mathcal{Q}$ vanishes identically. The coloured horizontal lines indicate the six anisotropic BAO redshifts adopted individually as pivots. The right
    panels show the median $\mathcal{Q}(z,z_\ast)$ corresponding to the horizontal slices of the heat maps.
    The error bars represent the values
    obtained directly from the BAO distance measurements and the fiducial $\Lambda$CDM fit
    with their corresponding $1\sigma$ uncertainties.}
    \label{fig:Q_heatmap}
\end{figure*}

The dependence of the differential AP statistic on the
choice of pivot can be made explicit by considering
two arbitrary reference redshifts $z_\ast$ and
$z_\ast'$, for which
\begin{equation}
    \mathcal{Q}(z,z_\ast')
    =\mathcal{Q}(z,z_\ast)
    -\mathcal{Q}(z_\ast',z_\ast).
    \label{eq:AP_repivot}
\end{equation}
Thus, for a given realization of the reconstructed AP
distortion, changing the pivot introduces only a
redshift-independent additive shift.

In particular, the first and second derivatives of the
differential AP statistic satisfy
\begin{align}
    \frac{\partial\mathcal{Q}(z,z_\ast)}{\partial z}
    &=\frac{d\ln\mathcal{A}(z)}{dz},
    \label{eq:AP_first_derivative}\\
    \frac{\partial^2\mathcal{Q}(z,z_\ast)}{\partial z^2}
    &=\frac{d^2\ln\mathcal{A}(z)}{dz^2}.
    \label{eq:AP_second_derivative}
\end{align}
Both derivatives are independent of the choice of
pivot redshift. Equivalently,
\begin{equation}
    \frac{\partial^2\mathcal{Q}(z,z_\ast)}
    {\partial z\,\partial z_\ast}=0.
    \label{eq:AP_mixed_derivative}
\end{equation}
The locations of the extrema and inflection points
are consequently invariant under a change of pivot
for each reconstructed realization, although the
locations and number of zero crossings may vary.

The dependence on the pivot redshift is illustrated
in Fig.~\ref{fig:Q_heatmap}, where the reconstructed $\mathcal{Q} (z, z_\ast) $ is shown in the $(z,z_\ast)$ plane for
both reconstruction methods. Each horizontal slice
corresponds to the redshift evolution of
$\mathcal{Q}(z,z_\ast)$ for a fixed choice of the pivot $z_{\ast}$.

Both heat maps exhibit the expected antisymmetry about the diagonal which follows from the definition of $\mathcal{Q} (z, z_\ast)$ in Eq.~\eqref{Eq: Q_z_zstar} which has the property 
\begin{equation}
    \mathcal{Q}(z,z_\ast)
    =-\mathcal{Q}(z_\ast,z).
    \label{eq:AP_antisymmetry}
\end{equation}
While the vanishing of $\mathcal{Q}$ along the diagonal
$z=z_\ast$ is guaranteed by construction, additional
off-diagonal zero contours identify pairs of distinct
redshifts at which the relative AP distortion
$\mathcal{A}(z)$ assumes the same value.

For example, a horizontal slice through the sequential
ensemble reconstruction at $z_\ast=1.50$ exhibits
three approximate zero crossings at $z\simeq0.69$,
$1.50$, and $2.30$. The corresponding crossings for
the \textit{parallel bootstrap} reconstruction occur near
$z\simeq0.68$, $1.50$, and $2.30$. Such multiple
crossings would be absent for a strictly monotonic
evolution of $\mathcal{A}(z)$.

The right panels of Fig.~\ref{fig:Q_heatmap} illustrate the reconstructed differential AP statistic when each of the six anisotropic BAO redshifts is adopted in turn as the pivot. The curve corresponding to the pivot redshift  $z_\ast=0.510$ (the lowest BAO redshift), is separated for the curves corresponding to the other remaining pivot choices and is apparent in both reconstruction methods.

For the \textit{sequential ensemble} reconstruction, adopting
any of the remaining five BAO redshifts as the pivot
shifts, the representative curve upwards by approximately $0.070$--$0.092$. The spread among these shifts is approximately $0.022$. The curves corresponding to $z_\ast=0.706$, $1.484$, and $2.330$ nearly coincide, whereas the largest shift occurs for $z_\ast=0.934$. The pivot at $z_\ast=1.321$ gives an intermediate shift of approximately $0.081$.

\begin{figure*}[!ht]
    \centering
    \includegraphics[width=0.91\textwidth]{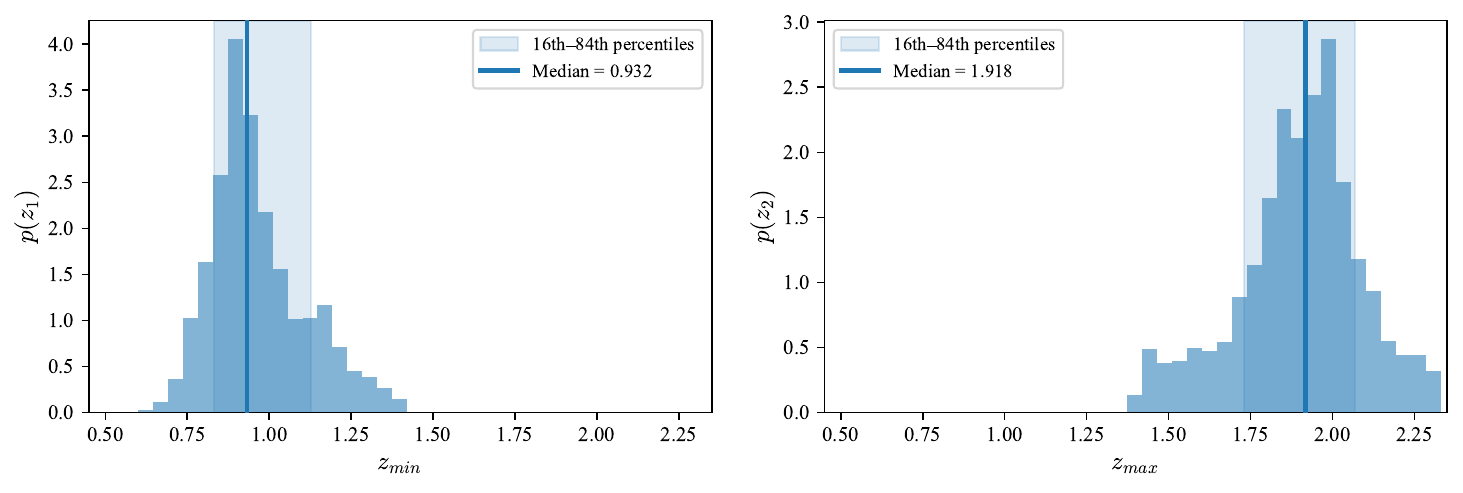}
    \caption{\justifying Distributions of the characteristic
    redshifts corresponding to the local minimum
    $z_{\rm min}$ (left) and local maximum $z_{\rm max}$
    (right) of the reconstructed differential AP
    statistic obtained using the \textit{sequential ensemble}
    method. The shaded regions denote
    the 16th and 84th percentiles intervals,
    and the vertical lines indicate the medians.}
    \label{fig:z1_z2_distribution_AP_Sequential}
\end{figure*}

\begin{figure*}[!ht]
    \centering
    \includegraphics[width=0.91\textwidth]{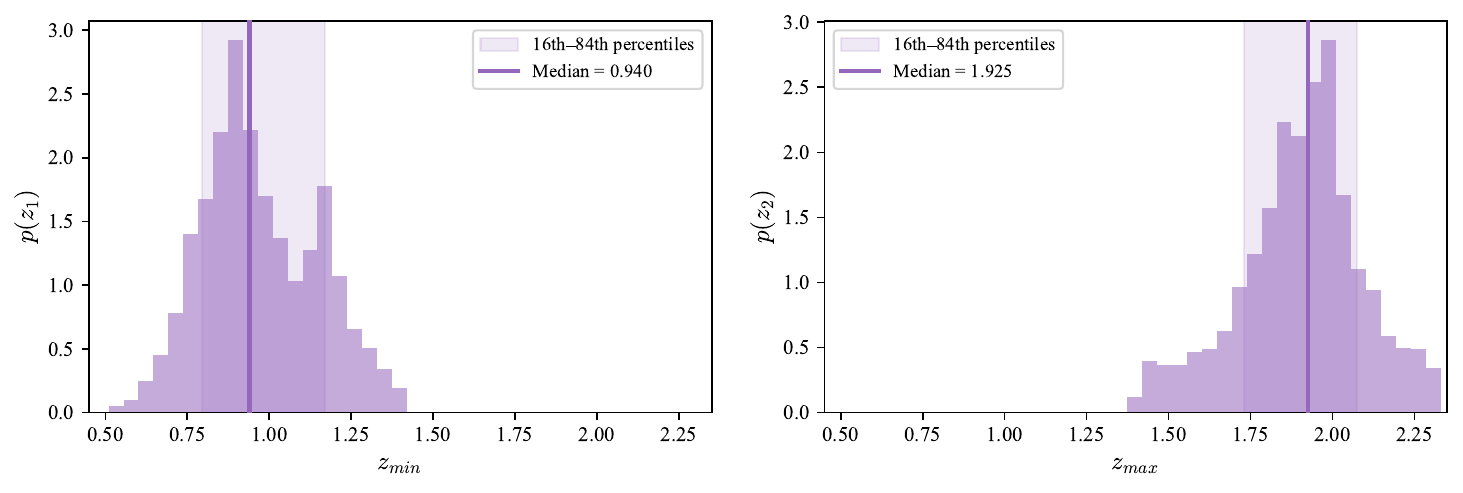}
    \caption{\justifying Distributions of the characteristic
    redshifts corresponding to the local minimum
    $z_{\rm min}$ (left) and local maximum $z_{\rm max}$
    (right) of the reconstructed differential AP
    statistic obtained using the \textit{parallel bootstrap}
    method. The shaded regions denote
    the 16th and 84th percentiles intervals,
    and the vertical lines indicate the medians.}
    \label{fig:z1_z2_distribution_AP_Parallel}
\end{figure*}

These results indicate that the largest contrast in
the reconstructed relative AP distortion occurs
between the lowest BAO redshift and redshifts around
$z\simeq1$, whereas several widely separated redshifts
exhibit comparatively similar relative AP distortions.

The same qualitative trend is visible in the actual  BAO
measurements prior to any GP interpolation and reconstruction. For
$z_\ast=0.510$ and the sequential fiducial fit, the
measured distances~\cite{DESI2025} yield
$\mathcal{Q}\simeq-0.028$ at $z=0.706$ and
approximately $-0.067$ at both $z=0.934$ and $1.321$.
The statistic subsequently increases to approximately
$-0.029$ at $z=1.484$ and decreases to $-0.049$ at
$z=2.330$. Changing the pivot preserves the ordering
of these central values.

The comparatively distinct behaviour associated with
$z=0.510$ motivates an investigation of the extent to
which the reconstructed relative AP evolution is
influenced by the lowest-redshift BAO measurement.
However, changing the pivot is not equivalent to
removing the corresponding measurement from the
analysis. 

It is also important to distinguish the exact
pivot-translation property of individual realizations
from that of their  posterior summaries.
Although Eq.~\eqref{eq:AP_repivot} holds for each
realization, the  medians evaluated separately
for different pivots need not be related by an exactly
constant vertical displacement. Consequently, small
differences in the shapes of the representative
reconstructed curves do not necessarily indicate
a violation of the pivot-translation identity.

\paragraph{Nonmonotonic evolution and characteristic redshifts.}

The reconstructed median of $\mathcal{Q}$ exhibits
a nonmonotonic redshift evolution in both reconstruction
methods. To interpret this behaviour, we express its
first derivative as
\begin{equation}
    \frac{\partial\mathcal{Q}(z,z_\ast)}{\partial z}
    =
    \frac{d\ln F(z)}{dz}
    -
    \frac{d\ln F_{\rm fid}(z)}{dz}.
    \label{eq:AP_logarithmic_evolution}
\end{equation}
The sign of this derivative determines whether the
logarithmic rate of evolution of the reconstructed
AP parameter is larger or smaller than that predicted
by the fiducial cosmology.

The local minimum near $z\simeq1$ corresponds to a
change from a smaller to a larger logarithmic rate
of evolution of the reconstructed AP parameter with
increasing redshift, relative to the fiducial
prediction. The subsequent local maximum near
$z\simeq1.9$ corresponds to a reversal of this
behaviour. At either extremum, the logarithmic
slopes of the reconstructed and fiducial AP
parameters coincide.

For a given realization, the characteristic redshifts
$z_{\rm min}$ and $z_{\rm max}$ can be defined through
\begin{align}
    \mathcal{Q}'(z_{\rm min},z_\ast)&=0,
    &
    \mathcal{Q}''(z_{\rm min},z_\ast)&>0,
    \\
    \mathcal{Q}'(z_{\rm max},z_\ast)&=0,
    &
    \mathcal{Q}''(z_{\rm max},z_\ast)&<0.
\end{align}
Their locations are independent of the choice of
pivot, as follows from
Eqs.~\eqref{eq:AP_first_derivative}
and~\eqref{eq:AP_second_derivative}.

Figures~\ref{fig:z1_z2_distribution_AP_Sequential}
and~\ref{fig:z1_z2_distribution_AP_Parallel} show the
distributions of the characteristic redshifts obtained
from the two reconstruction methods. Although the
distributions exhibit concentrations around
$z_{\rm min}\simeq1$ and $z_{\rm max}\simeq1.9$,
their broad and non-Gaussian nature reflects the
uncertainties associated with identifying the extrema
of the reconstructed statistic.

The nonmonotonic evolution of the differential AP
statistic is already apparent in the central values
of the measured BAO distances, independently of the
GP interpolation. Both reconstruction procedures
recover this qualitative behaviour with comparable
amplitudes. Furthermore, the invariance of the shape
under changes of pivot establishes that the inferred
evolution is insensitive to the choice of reference
redshift.

The physical significance of these features depends
on their amplitude and redshift dependence relative
to those expected in the fiducial cosmology. As
demonstrated by the subsequent mock analysis, the
reconstruction procedure itself can introduce some 
nonmonotonic features even for an underlying
$\Lambda$CDM cosmology. This motivates a quantitative
assessment of the observed departures and an
investigation of their implications for the kinematic
evolution of cosmic expansion.
Nevertheless, since $F=D_MH/c$, the reconstructed
relative evolution of the AP parameter reflects the
interplay between the instantaneous expansion rate
and the integrated expansion history. This motivates
an investigation of the kinematic implications of
the reconstructed departures through the cosmic
deceleration parameter.

\subsection{Kinematic interpretation of the differential AP test}
\label{sec:AP_kinematics}

The differential AP statistic provides a geometrical
diagnostic of the relative evolution of the AP
parameter. To investigate the corresponding
implications for the expansion history, we now
establish its connection with the cosmic deceleration
parameter.

Models with dynamical dark
energy~\cite{Caldwell1998,Linder2003} and theories of
modified gravity~\cite{DeFelice2010,Clifton2012} can
predict similar background expansion
histories~\cite{Song2007}. Rather than attributing
the reconstructed departures to a specific
cosmological model, we adopt a kinematic
approach~\cite{ShapiroTurner2006} based on the
deceleration parameter $
    q(z)\equiv-{a\ddot a}/{\dot a^2}$, 
where overdots denote differentiation with respect
to cosmic time. In terms of the Hubble expansion
rate, the deceleration parameter is given by
\begin{equation}
    q(z)=(1+z)\frac{H'(z)}{H(z)}-1,
    \label{eq:q_H_relation}
\end{equation}
where a prime denotes differentiation with respect
to redshift.
To express $q(z)$ in terms of the AP observable, we now
assume spatial flatness. Differentiating
$F(z)=D_M(z)/D_H(z)$ therefore gives
\begin{equation}
 q(z)=(1+z)\frac{F'(z)-1}{F(z)} -1.
 \label{eq:q_F_form}
\end{equation}
Subtracting the corresponding expression for the flat
fiducial model, gives
the difference $\Delta q(z)\equiv q(z)-q_{_{\rm fid}(z)}$,
\begin{equation}
 \begin{aligned}
 \frac{\Delta q(z)}{(1+z)} =\Biggl[&
 \frac{F'(z)}{F(z)}-\frac{F'_{\rm fid}(z)}{F_{\rm fid}(z)}
 +\frac{1}{F_{\rm fid}(z)}-\frac{1}{F(z)}\Biggr].
 \end{aligned}
 \label{eq:delta_q_intermediate}
\end{equation}

\begin{figure*}[t]
    \centering
    \includegraphics[width=0.45\textwidth]{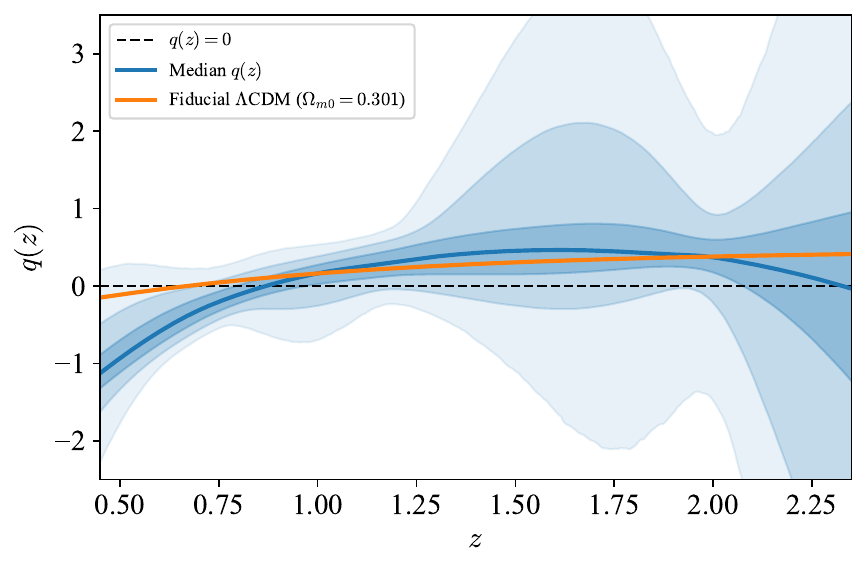}
    \includegraphics[width=0.45\textwidth]{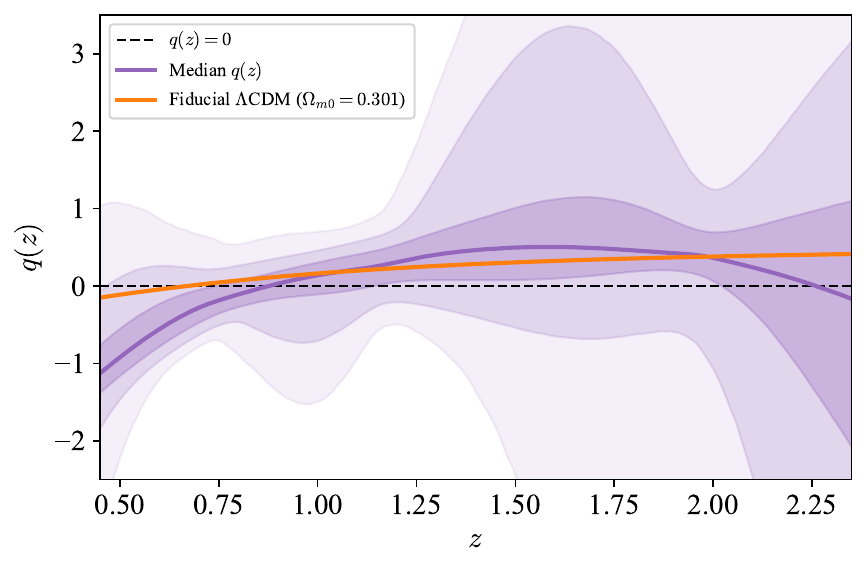}
    \caption{\justifying Deceleration parameter inferred
    from the anisotropic DESI DR2 BAO measurements
    assuming a spatially flat FLRW geometry. The blue
    (left) and purple (right) curves show the 
    medians for the \textit{sequential ensemble} and parallel
    bootstrap methods, respectively. The shaded regions denote the $68\%$, $95\%$, and $99.7\%$ percentile intervals from darkest to lightest.
    The orange curves show the best-fitting flat
    $\Lambda$CDM model with $\Omega_{m0}=0.301$.
    The horizontal dashed lines separate accelerated
    from decelerated expansion.}
    \label{fig:AP_q_reconstruction}
\end{figure*}

The first two terms in brackets give the difference
between the logarithmic slopes of the reconstructed and
fiducial AP parameters. 
In terms of $\mathcal{Q}(z, z_{\ast}) $ and its derivative 
$\mathcal{Q}'(z,z_\ast)=s'(z)-t'(z)$, 
we can therefore write
Eq.~\eqref{eq:delta_q_intermediate} as
\begin{equation}
 \frac{\Delta q(z)}{(1+z)} =
 \mathcal{Q}'(z,z_\ast)
 +\frac{1-e^{-C-\mathcal{Q}(z,z_\ast)}}{F_{\rm fid}(z)}.
 \label{eq:delta_q_final}
\end{equation}
where, we define $ C(z_{\ast}) \equiv s(z_\ast)-t(z_\ast)$. 
Although $C$ is constant with respect to $z$, its value
depends on the pivot. Holding the reconstructed and
fiducial functions fixed, we have
\begin{equation}
 \begin{aligned}
 \frac{\partial C}{\partial z_\ast}
 &=s'(z_\ast)-t'(z_\ast),\\
 \frac{\partial\mathcal{Q}}{\partial z_\ast}
 &=-s'(z_\ast)+t'(z_\ast).
 \end{aligned}
\end{equation}
The two contributions cancel exactly, so that
\begin{equation}
 \frac{\partial}{\partial z_\ast}
 \left[C(z_{\ast})+\mathcal{Q}(z,z_\ast)\right]=0.
 \label{eq:CQ_anchor_independence}
\end{equation}
Further, since $\mathcal{Q}'(z,z_\ast)=s'(z)-t'(z)$, 
\begin{equation}
 \frac{\partial\mathcal{Q}'(z,z_\ast)}{\partial z_\ast}=0.
 \label{eq:Qprime_anchor_independence}
\end{equation}
Both terms in Eq.~\eqref{eq:delta_q_final} are therefore
independent of the pivot, and hence
\begin{equation}
 \frac{\partial\Delta q(z)}{\partial z_\ast}=0.
 \label{eq:delta_q_anchor_independence}
\end{equation}

The kinematic deviation $\Delta q(z)$ is thus
independent of the pivot redshift, although its
determination from the differential AP statistic
requires the offset $C(z_\ast)$. This cancellation
holds for each joint realization of the reconstructed
and fiducial AP functions and need not hold when
their marginal posterior summaries are combined
separately.

It is important to distinguish the invariance of
$\mathcal{Q}$ under a redshift-independent
multiplicative transformation of $F$ from the
properties of the reconstructed deceleration
parameter. While such a multiplicative discrepancy
cancels identically in $\mathcal{Q}$, it generally
affects $q(z)$. Thus, although the sound
horizon and the absolute Hubble scale cancel in the
AP observable, the absolute value of the
dimensionless AP parameter remains relevant to
the reconstruction of $q(z)$.

At a characteristic redshift $z_c$ satisfying
$\mathcal{Q}'(z_c,z_\ast)=0$, the logarithmic
slopes of the reconstructed and fiducial AP
parameters coincide. Equation~\eqref{eq:delta_q_final}
then reduces to
\begin{equation}
    \Delta q(z_c)
    =(1+z_i)
    \left[
        \frac{1}{F_{\rm fid}(z_c)}
        -\frac{1}{F(z_c)}
    \right].
\end{equation}
Consequently, the extrema of the differential AP
statistic do not necessarily correspond to redshifts
at which the reconstructed and fiducial deceleration
parameters coincide. Such an agreement occurs at
an extremum only if the reconstructed and fiducial
AP parameters also agree at that redshift.

The differential AP statistic and the deceleration
parameter therefore provide complementary descriptions
of the expansion history. The former characterizes
the relative AP evolution between two redshifts,
whereas the latter probes the local logarithmic
evolution of the Hubble expansion rate. However, since both
quantities are inferred from the same AP measurements,
their reconstructions are statistically correlated
and do not constitute independent cosmological probes.

Figure~\ref{fig:AP_q_reconstruction} shows the reconstructed
deceleration parameter $q(z)$ obtained using the
\textit{sequential ensemble} and \textit{parallel bootstrap}
methods, together with their corresponding best-fitting
flat $\Lambda$CDM predictions. Both methods yield
qualitatively similar acceleration histories. At
$z=0.510$, the reconstructed medians are approximately
$q=-0.90$ and $-0.88$, respectively, compared with
$q_{\rm fid}\simeq-0.11$, suggesting enhanced acceleration
at low redshifts. The departure at the pivot, where
$\mathcal{Q}=0$ by construction, follows from
Eq.~\eqref{eq:delta_q_final}, since neither
$\mathcal{Q}'$ nor the pivot offset $C$ necessarily
vanishes there. The transition from deceleration to
acceleration occurs in the reconstructed median curves
at $z\simeq0.87$ and $0.88$, respectively, compared
with $z\simeq0.67$ in the fiducial cosmologies, suggesting
an earlier onset of late-time acceleration.
The reconstructed medians cross their respective
fiducial predictions near $z\simeq1.0$--$1.05$ and
again near $z\simeq1.98$. These crossings occur close
to the characteristic extrema of $\mathcal{Q}$,
consistent with Eq.~\eqref{eq:delta_q_final}.
Between these redshifts, both reconstructions suggest
enhanced deceleration, reaching maximum values of
$q\simeq0.47$ and $0.51$ near $z\simeq1.6$, compared
with $q_{\rm fid}\simeq0.32$. At higher redshifts,
both medians decrease and approach a second zero
crossing near $z\simeq2.3$. However, the sparse
sampling between the quasar and Ly$\alpha$ forest
measurements at $z=1.484$ and $2.330$~\cite{DESI2025}
leaves the derivative of the AP parameter poorly
constrained~\cite{Seikel2012}, precluding a reliable
physical interpretation of this feature.
The principal difference between the two methods
lies in the reconstructed uncertainties. For the
\textit{sequential ensemble} method, the fiducial
prediction lies above the $2\sigma$ band over
$0.510\lesssim z\lesssim0.72$, whereas it remains
within the $2\sigma$ band throughout the observed
range for the \textit{parallel bootstrap} method.
Furthermore, as demonstrated by the mock analysis
below, the reconstruction can enhance the inferred
low-redshift acceleration even for an underlying
$\Lambda$CDM cosmology. The reconstructed medians
therefore suggest a systematic variation in the
acceleration history relative to the fiducial model,
although the present uncertainties limit the
statistical significance of these departures.

To investigate whether some of the
reconstructed features may arise from
the reconstruction methodology rather than
from the underlying expansion history,
we next consider mock BAO measurements
generated assuming a flat $\Lambda$CDM
cosmology.

\subsection{Validation using mock $\Lambda$CDM measurements}
\label{sec:AP_mock_validation}

\begin{figure*}[t]
    \centering
    \includegraphics[width=0.45\textwidth]{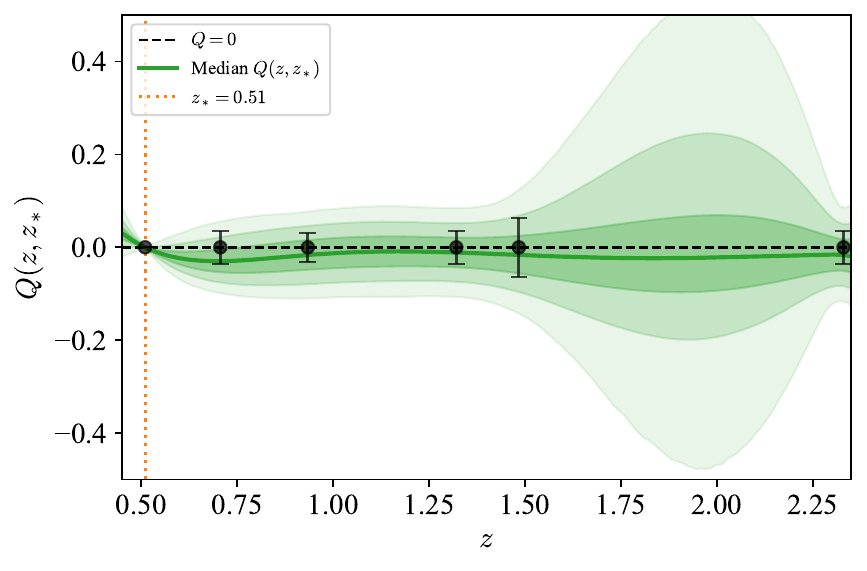}
    \hspace{0.02\textwidth}
    \includegraphics[width=0.45\textwidth]{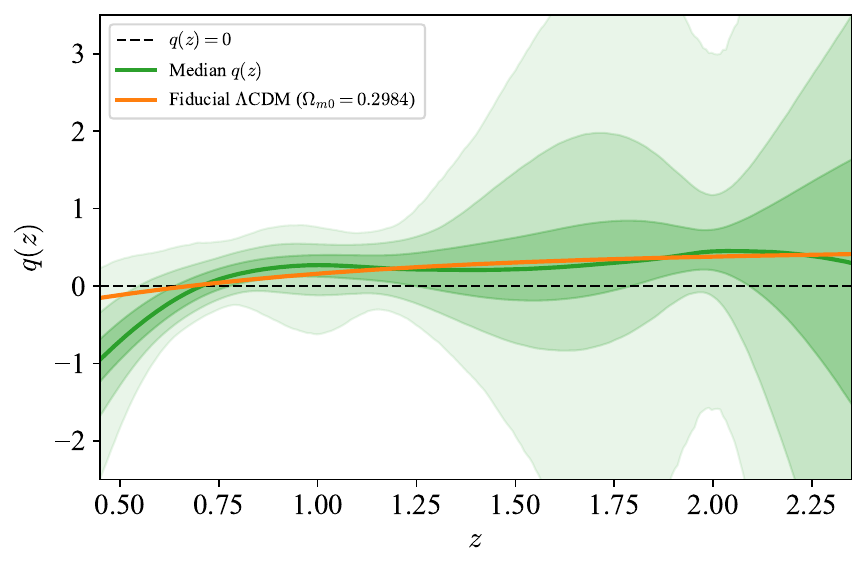}
    \caption{\justifying
    Reconstruction of the differential AP statistic
    $\mathcal{Q}(z,z_\ast)$ for $z_\ast=0.510$ (left) and the
    deceleration parameter $q(z)$ (right) from mock anisotropic BAO
    measurements. The mock uses the mean distances predicted by
    spatially flat $\Lambda$CDM at the DESI DR2 redshifts and the
    covariance matrix of the observed BAO measurements. The solid
    blue curves show the medians. The shaded bands show
    the  $1\sigma$, $2\sigma$, and $3\sigma$ intervals,
    from darkest to lightest. In the left panel, the points with
    error bars show the values obtained directly from the mock
    distances, and the vertical dotted line marks the pivot.
    The horizontal dashed lines indicate the AP null expectation
    (left) and the boundary between accelerated and decelerated
    expansion (right). The orange curve shows the fiducial flat
    $\Lambda$CDM prediction for $\Omega_{m0}=0.2984$.
    Both reconstructions outside $0.510\leq z\leq2.330$ are
    extrapolations.}
    \label{fig:AP_mock_reconstruction}
\end{figure*}

To assess which features of the DESI DR2 reconstructions can arise
even when the underlying expansion follows spatially flat
$\Lambda$CDM, we repeat the analysis using mock anisotropic BAO
measurements. At each of the six DESI DR2 anisotropic BAO redshifts,
we set the central values of $D_M/r_d$ and $D_H/r_d$ to their
predicted $\Lambda$CDM means. We adopt the same covariance matrix
as for the observed DESI DR2 BAO measurements, preserving the
measurement uncertainties and correlations of the input distance
ratios. The two analyses therefore share the same redshift
sampling, input covariance and reconstruction procedure. Only
the central values of the BAO observables differ.

For the parameters $\boldsymbol{\theta}_{\rm mock}$ of the
generating cosmology, the mock AP observable and its logarithm are
\begin{equation}
    \begin{aligned}
        F_{\rm mock}(z_i)
        &=\frac{D_M^{\Lambda{\rm CDM}}(z_i;\boldsymbol{\theta}_{\rm mock})}
                {D_H^{\Lambda{\rm CDM}}(z_i;\boldsymbol{\theta}_{\rm mock})},\\
        s_{\rm mock}(z_i)&=\ln F_{\rm mock}(z_i).
    \end{aligned}
\end{equation}
When the generating cosmology also serves as the reference model,
the underlying differential AP statistic satisfies
\begin{equation}
    \mathcal{Q}_{\rm true}(z,z_\ast)=0.
    \label{eq:AP_mock_null}
\end{equation}
In the reconstruction, we fit the fiducial matter density to the
mock AP measurements and propagate the measurement uncertainties
as in the DESI DR2 analysis. The reconstructed median can
therefore differ from the exact null prediction.

This comparison isolates how changes in the central BAO values
propagate through the transformation to the logarithmic AP
observable, the fiducial fit and the Gaussian process (GP)
reconstruction. Even with a common input covariance, the
uncertainties after the logarithmic transformation can depend on
the central values. Features common to both reconstructions may
reflect the adopted GP prior, the finite redshift sampling and the
observational uncertainties. The mock provides a controlled test
of which features can arise under these conditions.

\paragraph{Reconstruction of the differential AP statistic.}
The left panel of Fig.~\ref{fig:AP_mock_reconstruction} shows that
the mock reconstruction remains close to the null expectation.
The  $1\sigma$ band includes zero over nearly the entire
observed redshift range. Starting from zero at the pivot, the
median falls to $\mathcal{Q}\simeq-0.03$ near $z\simeq0.7$ and
then rises towards zero. Thus, the reconstruction can exhibit
weak nonmonotonicity even when the input satisfies the null
criterion exactly. Changing the pivot shifts each individual
realization by a constant and preserves its extrema. This
invariance alone gives no information about the physical origin
of the extrema.

At the same pivot, the DESI DR2 \textit{sequential ensemble} median
reaches a broader minimum of $\mathcal{Q}\simeq-0.092$ near
$z\simeq1$. At the respective minima, the AP ratio
$F(z)/F(z_\ast)$ lies approximately $8.8\%$ below its fiducial
value for DESI DR2 and $3\%$ below it for the mock. The DESI DR2
minimum is therefore about three times as deep as the mock
minimum, and the negative departure extends over a wider
intermediate-redshift interval. The factor of three describes
the depth of the two minima and carries no direct statistical
significance.

\paragraph{Reconstruction of the deceleration parameter.}
Near the lowest measured redshift, the median $q(z)$ inferred
from the mock falls well below the fiducial prediction
(Fig.~\ref{fig:AP_mock_reconstruction}, right panel). A similar
feature appears in the DESI DR2 reconstruction. The apparent
enhancement of low-redshift acceleration can therefore arise
even for a $\Lambda$CDM expansion history.

Since $q(z)$ depends directly on the derivative of the logarithmic AP observable and, for the RBF kernel, both the kernel functions and its derivative approach zero sufficiently
far from the data. Thus near a boundary the data
constrain the slope mainly from one side, so the inferred
acceleration can be sensitive to the prior. The mock comparison
alone cannot isolate the contribution of the prior to this effect.

The  median of $q(z)$ crosses zero near $z\simeq0.7$
in the mock analysis and at $z\simeq0.87$--$0.88$ in the two
DESI DR2 reconstructions. The higher crossing redshift suggests
an earlier onset of acceleration in the observational
reconstructions. Estimating the uncertainty in the transition
epoch requires examining the crossings of individual
realizations.

At intermediate redshifts, the excess deceleration relative to
the respective fiducial predictions is larger for DESI DR2 than
for the mock. The uncertainty bands widen considerably between
the measurements at $z=1.484$ and $z=2.330$. Towards the upper
boundary, the median $q(z)$ declines in both reconstructions.
Given this shared behaviour and the large uncertainties, a
second zero crossing of the DESI DR2 median provides insufficient
evidence for an additional epoch of accelerated expansion.

\paragraph{Statistical and cosmological implications}
With the lowest anisotropic BAO redshift as the pivot, the
\textit{sequential ensemble} and \textit{parallel bootstrap} methods both recover
a broad negative departure from the fiducial AP evolution near
redshift unity. The departure is deeper and extends over a wider
redshift range than in the mean $\Lambda$CDM mock. Agreement
between the methods shows that the result persists across the
two uncertainty treatments, although both rely on the same
observations.

The mock also exhibits a nonmonotonic differential AP statistic
and apparent changes in acceleration near the redshift boundaries.
These features alone cannot establish a departure from
$\Lambda$CDM. The apparent shift in the onset of acceleration
remains uncertain.

The shared DESI DR2 covariance preserves the measurement
uncertainties and correlations in the mock input. Neither the
 intervals nor a single mock evaluated at the model
mean establishes how often statistical fluctuations would
produce a departure as large as the observed one. Assessing
its global significance would require repeating the full
analysis, including the fiducial fit, on independent
$\Lambda$CDM mocks with observational noise.

\section{The Joint Alcock-Paczy\'nski-Etherington test}

The preceding analysis uses BAO data only. The  analysis reveals a broad suppression of
$\mathcal{Q}$ at intermediate redshifts, a feature common
to both reconstruction methods, although its statistical
significance depends on the treatment of uncertainties.
This raises the question of whether the departure from
the fiducial AP evolution is accompanied by a corresponding
evolution of the distance-duality ratio. The transverse
comoving distance $D_M$ plays a central role in this
investigation, entering the AP and Etherington diagnostics
with opposite signs in their logarithmic forms. A joint
analysis therefore allows us to examine the consistency
of radial BAO, transverse BAO, and luminosity distance
measurements while accounting for their statistical
dependence. To this end, we extend the data vector to
include Type~Ia supernova (SN~Ia) measurements of the
distance modulus $\mu$ and jointly reconstruct
$\mathcal{Q}(z,z_\ast)$ and $\mathcal{E}(z,z_\ast)$.

We now extend the our analysis to jointly include the BAO and Type Ia supernova data. The existing data vector is extended by adding Type Ia supernova measurements of the distance modulus $\mu$. 
The luminosity distance is related to the distance 
modulus by $\mu=5\log_{10}[D_L/(1\,\mathrm{Mpc})]+25$. We therefore 
define the dimensionless logarithmic luminosity distance as
\begin{equation}
    \ell(z)\equiv\ln\!\left[\frac{D_L(z)}{1\,\mathrm{Mpc}}\right]
    =\frac{\ln 10}{5}(\mu-25).
\end{equation}

To describe the comparison between SN luminosity distances and BAO transverse distances, we use the Etherington parameter
\begin{equation}
    \eta(z)\equiv\frac{D_L(z)}{(1+z)D_M(z)}
    =\frac{D_L(z)}{(1+z)^2D_A(z)}.
\end{equation}
Etherington distance duality corresponds to $\eta(z)=1$ at every 
redshift. The added SN observable then allows us to define
\begin{equation}
    \mathcal{E}(z,z_*)=
    \ln\!\left[\frac{\eta(z)}{\eta(z_*)}\right].
\end{equation}
Using $x=\ln[D_M/r_d]$ and 
$\ell=\ln[D_L/(1\,\mathrm{Mpc})]$, we can express this statistic as
\begin{equation}
\begin{aligned}
    \mathcal{E}(z,z_*)=\ell(z)-\ell(z_*)+x(z_*)-x(z)-\ln\!\left(\frac{1+z}{1+z_*}\right).
\end{aligned}
\end{equation}
The Etherington distance duality predicts $\mathcal{E}(z,z_*)=0$. 
More generally, this pivoted statistic tests for redshift evolution 
in $\eta$. Any redshift-independent departure from unity cancels 
between the two redshifts. The pivoted form also cancels the 
constant SN calibration and BAO sound-horizon scales.

We now consider the joint reconstruction of the Alcock--Paczy\'nski 
statistic $\mathcal{Q}(z,z_*)$, defined in the preceding analysis, 
and the Etherington statistic $\mathcal{E}(z,z_*)$. The Alcock--Paczy\'nski--Etherington (APE) framework unifies both BAO and SN observations 
into a single hierarchical Gaussian process model. By explicitly 
mapping the physical relationships connecting the cosmic expansion 
rate, the transverse comoving distance, and the luminosity distance, 
this framework directly infers the underlying geometry and tests 
for distance-duality violations simultaneously.

Our data vector for this analysis is therefore 
\begin{equation}
    \mathbf{d}_{\rm joint}=
    \begin{pmatrix}
        \mathbf{s}\\
        \mathbf{x}\\
        \boldsymbol{\ell}
    \end{pmatrix},
\end{equation}
where $\mathbf{s}$ and $\mathbf{x}$ are the transformed logarithmic BAO 
observables, and $\boldsymbol{\ell}$ is the transformed supernova 
observable. For $N$ paired BAO measurements and $M$ 
supernova measurements, the joint data vector $\mathbf{d}_{\rm joint}$ 
is of dimension $2N+M$.

In the preceding BAO-only analysis, the logarithmic BAO data 
vector $\mathbf{u}$, defined in 
Eq.~(\ref{EQ: Log_transformed_data_vector_u}), was projected 
onto the logarithmic distance-ratio vector $\mathbf{s}$ through 
the transformation $\mathbf{s}=\mathbf{B}_N\mathbf{u}$. For the 
present analysis, we extend this transformation to retain the 
logarithmic transverse distance vector $\mathbf{x}$ in addition 
to $\mathbf{s}$. Accordingly, we introduce the $2N\times 2N$ 
transformation matrix
\begin{equation}
    \mathbf{T}
    =
    \begin{pmatrix}
        \mathbf{I}_N & -\mathbf{I}_N\\
        \mathbf{I}_N & \mathbf{0}
    \end{pmatrix},
\end{equation}
where $\mathbf{I}_N$ is the $N\times N$ identity matrix. 
The first block row implements the previously defined 
transformation $\mathbf{s}=\mathbf{x}-\mathbf{y}$, while the 
second block row retains the logarithmic transverse distances 
$\mathbf{x}$.

For the SN data, if $\mathbf{C}_{\mu}$ is the covariance matrix 
of the measured SN distance moduli, the covariance of the 
transformed logarithmic luminosity distance is obtained as
\begin{equation}
    \mathbf{C}_{\ell}=
    \left(\frac{\ln 10}{5}\right)^2\mathbf{C}_{\mu}.
\end{equation}
Since the transformation from $\mu$ to $\ell$ is affine, 
this covariance transformation is exact.

Combining the transformed BAO and SN covariance matrices, the 
observational covariance of the joint data vector has the 
block structure
\begin{equation}
\mathbf{C}_{\rm joint} =
\left(
\begin{array}{c|c}
    {\mathbf{T}\mathbf{C}_u\mathbf{T}^{T}}
    & \mathbf{0} \\ \hline
    \mathbf{0} & {\mathbf{C}_\ell}
\end{array} 
\right).
\end{equation}
The zero off-diagonal blocks assume that the measurement errors of 
the two probes are independent. The resulting covariance matrix 
$\mathbf{C}_{\rm joint}$ has dimension
$(2N+M)\times(2N+M)$.

We model the late-time cosmic geometry and distance duality through 
three independent latent Gaussian processes:
\begin{align}
    s(z)&\sim\mathcal{GP}(m_s,k_s(z,z')),\\
    y(z)&\sim\mathcal{GP}(m_y,k_y(z,z')),\\
    v(z)&\sim\mathcal{GP}(0,k_v(z,z')),
\end{align}
where $s$ and $y$ are discussed in the earlier section. We remind ourselves that $s(z)=\ln[D_M(z)/D_H(z)]$ encapsulates 
the AP distortion, $y(z)=\ln[D_H(z)/r_d]$ represents the logarithmic radial expansion scale, and $v(z)=\ln\eta(z)$ directly characterizes departures from the standard distance-duality relation.

The constant prior mean functions $m_s$ and $m_y$ are fixed 
to the empirical means of the corresponding transformed BAO 
measurements,
\begin{equation}
    m_s=\frac{1}{N}\sum_{i=1}^{N}s_i,
    \qquad
    m_y=\frac{1}{N}\sum_{i=1}^{N}y_i,
\end{equation}
while a zero prior mean is adopted for $v(z)$, corresponding 
to the standard distance-duality relation $\eta(z)=1$ at 
the level of the mean function. Each GP is governed by a squared-exponential kernel
\begin{equation}
    k_\alpha(z,z')=\sigma_\alpha^2
    \exp\!\left[-\frac{(z-z')^2}{2\ell_\alpha^2}\right],
    ~~ \alpha\in\{s,y,v\}.
    \label{Eq.APE_Kernel_functions}
\end{equation}

These three independent GPs are related to the transformed 
observational data via the following relationships:
\begin{equation}
\begin{pmatrix}
    s \\
    x \\
    \ell
\end{pmatrix}
=
\begin{pmatrix}
    s \\
    s+y \\
    s+y+v+\ln(1+z)-b
\end{pmatrix}.
\label{Eq:s_x_l_definition_in_terms_of_gp}
\end{equation}
where $b$ is a redshift-independent nuisance calibration parameter 
that accounts for the relative normalization of the SN luminosity 
distances and the BAO distances, defined as
\begin{equation}
    b=-\ln\!\left(\frac{r_d}{1\,\mathrm{Mpc}}\right)
    -\frac{\ln 10}{5}\Delta M_B,
\end{equation}
where $\Delta M_B=M_B-M_B^{\rm fid}$ denotes the difference between 
the true SN absolute magnitude and the fiducial absolute magnitude 
adopted in constructing the SN distance moduli. For 
$r_d^{\rm fid}=147.09\,\mathrm{Mpc}$ and $\Delta M_B=0$, the 
fiducial value of the calibration parameter is 
$b^{\rm fid}\simeq-4.991$.

In the observational implementation for the SN sample, we
distinguish between the Hubble-diagram redshift $z_{\rm HD}$,
which is corrected for the observer's motion relative to the
cosmic microwave background (CMB) rest frame and the peculiar
velocity of the SN host galaxy, and the heliocentric redshift
$z_{\rm HEL}$, which is measured in the rest frame of the Sun.
The underlying latent fields $s(z)$, $y(z)$, and $v(z)$ are evaluated at $z=z_{\rm HD}$, while the redshift-dependent prefactor in the luminosity distance is evaluated using $z_{\rm HEL}$. Accordingly, the observational mapping for the SN measurements becomes \cite{Popovic2026}
\begin{align}
    \ell(z)
    =s(z)+y(z)+\ln(1+z_{\rm HEL})-b+v(z).
\end{align}
at $z=z_{\rm HD}$.
Throughout the joint GP analysis, the SN redshift grid 
$\mathbf{z}_{\rm S}$ corresponds to the Hubble-diagram 
redshifts $\mathbf{z}_{\rm HD}$, whereas the heliocentric 
redshifts enter explicitly through the deterministic 
term $\ln(1+\mathbf{z}_{\rm HEL})$.

Although the latent Gaussian processes $s(z)$, $y(z)$, and $v(z)$ 
are assumed to be mutually independent a priori, the
relationships above defined in Eq.~\ref{Eq:s_x_l_definition_in_terms_of_gp} induce correlations between the observables $s(z)$, $x(z)$, and $\ell(z)$. To construct the corresponding 
joint GP prior covariance, we denote the BAO and SN redshift sets 
by $\mathbf{z}_{\rm B}$ and $\mathbf{z}_{\rm S}$, respectively,
where
\begin{align}
    \mathbf{z}_{\rm B}
    &=\begin{pmatrix}
        z_1^{\rm B}&\cdots&z_N^{\rm B}
    \end{pmatrix}^{T},\\
    \mathbf{z}_{\rm S}
    &=\begin{pmatrix}
        z_1^{\rm S}&\cdots&z_M^{\rm S}
    \end{pmatrix}^{T}.
\end{align}
For each latent process $a\in\{s,y,v\}$, the kernel can be evaluated between redshifts belonging to either the BAO or the SN dataset. Using the relationships between the latent fields and the observables of interest, and exploiting the prior independence of $s(z)$, $y(z)$, and $v(z)$, the individual covariance functions at fixed GP kernel hyperparameters and 
calibration parameter $b$ can be obtained. 
Although the underlying latent fields are independent a priori, the observables are correlated through their dependence on the shared latent fields.
To construct the corresponding covariance matrix, we evaluate the kernels in Eq.~\ref{Eq.APE_Kernel_functions} on the respective BAO and SN redshift grids. 
For the combined data vector 
$\mathbf{d}_{\rm joint}=(\mathbf{s},\mathbf{x},
\boldsymbol{\ell})^T$,
the joint GP prior covariance is given by 

\begin{widetext}
\begin{equation}
    \boldsymbol{\Sigma}_{\rm GP}=
    \begin{pmatrix}
        \mathbf{K}^{ss}_{(N\times N)}
        & \mathbf{K}^{sx}_{(N\times N)}
        & \mathbf{K}^{s\ell}_{(N\times M)}\\
        \mathbf{K}^{xs}_{(N\times N)}
        & \mathbf{K}^{xx}_{(N\times N)}
        & \mathbf{K}^{x\ell}_{(N\times M)}\\
        \mathbf{K}^{\ell s}_{(M\times N)}
        & \mathbf{K}^{\ell x}_{(M\times N)}
        & \mathbf{K}^{\ell\ell}_{(M\times M)}
    \end{pmatrix},
\end{equation}
with matrix elements given by
\begin{align}
    (\mathbf{K}^{ss})_{ij}
    =(\mathbf{K}^{sx})_{ij}
    &= \mathrm{Cov}[s(z^{B}_i),s(z^{B}_j)]
    = k_s(z^{B}_i,z^{B}_j), \nonumber\\
    (\mathbf{K}^{s\ell})_{ip}
    &= \mathrm{Cov}[s(z^{B}_i),\ell(z^{S}_p)]
    = k_s(z^{B}_i,z^{S}_p), \nonumber\\
    (\mathbf{K}^{xx})_{ij}
    &= \mathrm{Cov}[x(z^{B}_i),x(z^{B}_j)]
    = k_s(z^{B}_i,z^{B}_j)+k_y(z^{B}_i,z^{B}_j), \nonumber\\
    (\mathbf{K}^{x\ell})_{ip}
    &= \mathrm{Cov}[x(z^{B}_i),\ell(z^{S}_p)]
    = k_s(z^{B}_i,z^{S}_p)+k_y(z^{B}_i,z^{S}_p), \nonumber\\
    (\mathbf{K}^{\ell\ell})_{pq}
    &= \mathrm{Cov}[\ell(z^{S}_p),\ell(z^{S}_q)]
    = k_s(z^{S}_p,z^{S}_q)+k_y(z^{S}_p,z^{S}_q)
    +k_v(z^{S}_p,z^{S}_q).
\end{align}

where indices $i,j\in[1\cdots N]$ and indices $p,q\in[1\cdots M]$. 
\end{widetext}

The nonzero off-diagonal blocks between the BAO and SN arise from their dependence on the shared latent fields $s(z)$ and $y(z)$. These correlations are induced by the GP prior and are distinct from the observational cross-covariances in $\mathbf{C}_{\rm joint}$.
The total covariance matrix entering the joint Gaussian likelihood is therefore
\begin{equation}
    \mathbf{C}_{\rm total}
    =\mathbf{C}_{\rm joint}+\boldsymbol{\Sigma}_{\rm GP},
\end{equation}
where $\mathbf{C}_{\rm joint}$ accounts for the observational 
uncertainties and their correlations, while 
$\boldsymbol{\Sigma}_{\rm GP}$ accounts for the covariance 
induced by the underlying latent Gaussian processes. Both 
$\mathbf{C}_{\rm joint}$ and $\boldsymbol{\Sigma}_{\rm GP}$ 
are of dimension $(2N+M)\times(2N+M)$.

The corresponding joint prior mean vector follows from the relationships between the latent fields and the observational channels:
\begin{equation}
    \mathbf{m}_{\rm joint}=
    \begin{pmatrix}
        m_s\mathbf{1}_{N}\\
        (m_s+m_y)\mathbf{1}_{N}\\
        (m_s+m_y-b)\mathbf{1}_{M}
        +\ln(1+\mathbf{z}_{\rm HEL})
    \end{pmatrix},
\end{equation}
where $\mathbf{1}_{N}$ and $\mathbf{1}_{M}$ denote 
vectors of ones of dimensions $N$ and $M$, respectively, 
and $\mathbf{z}_{\rm HEL}$ denotes the vector of heliocentric 
redshifts of the SN sample, with the logarithm evaluated 
element-wise. The SN redshift grid $\mathbf{z}_{\rm S}$ 
entering the kernel matrices corresponds to the Hubble-diagram 
redshifts $\mathbf{z}_{\rm HD}$.

The joint parameter vector, comprising the nuisance calibration 
parameter $b$ and the logarithms of the GP kernel 
hyperparameters, is defined as
\begin{equation}
\begin{aligned}
    \boldsymbol{\phi}_{\rm joint}
    =(b,\ln\sigma_s,\ln\ell_s
    \ln\sigma_y,\ln\ell_y,\ln\sigma_v,\ln\ell_v).
\end{aligned}
\end{equation}
The logarithm of the marginal likelihood of the joint data 
vector, obtained by analytically marginalizing over the latent 
Gaussian processes, is given by
\begin{equation}
\begin{aligned}
    \ln\mathcal{L}(\boldsymbol{\phi}_{\rm joint})
    ={}&
    -\frac{1}{2}
    (\Delta_{\rm joint})^T
    \mathbf{C}_{\rm total}^{-1}\
    (\Delta_{\rm joint})\\
    &-\frac{1}{2}\ln|\mathbf{C}_{\rm total}|-\frac{2N+M}{2}\ln(2\pi).
\end{aligned}
\end{equation}
where $\Delta_{\rm joint} = \mathbf{d}_{\rm joint}-\mathbf{m}_{\rm joint}$
The joint parameter vector $\boldsymbol{\phi}_{\rm joint}$ 
is sampled using an affine-invariant ensemble MCMC sampler, 
adopting broad uniform priors on the nuisance calibration 
parameter $b$ and on the logarithms of the GP kernel 
hyperparameters. The latter correspond to log-uniform priors 
on the kernel amplitudes and correlation length scales.

Having established the joint GP framework and sampled the joint parameter vector $\boldsymbol{\phi}_{\rm joint}$, we proceed to 
reconstruct the latent fields $s(z)$, $y(z)$, and $v(z)$ from their joint posterior predictive distribution on a common prediction grid 
$\{z_{r,a}\}_{a=1}^{R}$, where $R$ is the number of points on the reconstruction grid.
The prediction grid includes the pivot redshift $z_*$ at which the null statistics are referenced. The corresponding joint latent prediction vector is defined as
\begin{equation}
    \mathbf{f}_r=
    \begin{pmatrix}
        \mathbf{s}_r\\
        \mathbf{y}_r\\
        \mathbf{v}_r
    \end{pmatrix},
\end{equation}
with each latent field evaluated on $\mathbf{z}_r$. The 
corresponding prior mean vector is given by
\begin{equation}
    \mathbf{m}_r=
    \begin{pmatrix}
        m_s\mathbf{1}_R\\
        m_y\mathbf{1}_R\\
        \mathbf{0}_R
    \end{pmatrix}.
\end{equation}
Owing to the prior independence of the three latent fields, 
their joint prior covariance matrix on the prediction grid 
takes the block-diagonal form
\begin{equation}
    \mathbf{K}_{rr}=
    \begin{pmatrix}
        \mathbf{K}_s^{rr}&\mathbf{0}&\mathbf{0}\\
        \mathbf{0}&\mathbf{K}_y^{rr}&\mathbf{0}\\
        \mathbf{0}&\mathbf{0}&\mathbf{K}_v^{rr}
    \end{pmatrix},
\end{equation}
where the elements of each kernel matrix are given by
\begin{equation}
    [\mathbf{K}_\alpha^{rr}]_{ij}=k_\alpha(z_{r,i},z_{r,j}),
    \qquad \alpha\in\{s,y,v\}.
\end{equation}
Here, indices $i,j$ runs from $1$ to $R$.

Using the relationships between the latent fields 
and the observational channels, the cross-covariance matrix 
between the latent prediction vector $\mathbf{f}_r$ and the 
joint observational vector $\mathbf{d}_{\rm joint}$ is given by
\begin{equation}
    \mathbf{K}_{rd}=
    \begin{pmatrix}
        \mathbf{K}_s^{rB}&\mathbf{K}_s^{rB}&\mathbf{K}_s^{rS}\\
        \mathbf{0}&\mathbf{K}_y^{rB}&\mathbf{K}_y^{rS}\\
        \mathbf{0}&\mathbf{0}&\mathbf{K}_v^{rS}
    \end{pmatrix},
\end{equation}
where
\begin{align}
    [\mathbf{K}_a^{rB}]_{ij}&=k_a(z_{r,i},z_j^B)
\end{align}
with index $i$ running from $1$ to $R$ and $j$ runs from $1$ to $N$. Similarly,
\begin{align}
    [\mathbf{K}_a^{rS}]_{ip}&=k_a(z_{r,i},z_p^S).
\end{align}
with index $i$ running from $1$ to $R$ and $p$ running from $1$ to $M$.
The matrices $\mathbf{K}_a^{rB}$ and $\mathbf{K}_a^{rS}$ have dimensions $R\times N$ and $R\times M$, respectively. Consequently, $\mathbf{K}_{rr}$ and $\mathbf{K}_{rd}$ have 
dimensions $3R\times3R$ and $3R\times(2N+M)$, respectively.

For a given realization of the joint parameter vector $\boldsymbol{\phi}_{\rm joint}$, conditioning on the joint observational data yields the posterior predictive distribution
\begin{equation}
    \mathbf{f}_r\mid\mathbf{d}_{\rm joint},
    \boldsymbol{\phi}_{\rm joint}
    \sim\mathcal{N}
    (\overline{\mathbf{f}}_r,
    \overline{\boldsymbol{\Sigma}}_{rr}),
\end{equation}
with posterior mean
\begin{equation}
\begin{aligned}
    \overline{\mathbf{f}}_r
    =\mathbf{m}_r
    +\mathbf{K}_{rd}\mathbf{C}_{\rm total}^{-1}
    (\mathbf{d}_{\rm joint}-\mathbf{m}_{\rm joint}),
\end{aligned}
\end{equation}
and posterior covariance
\begin{equation}
    \overline{\boldsymbol{\Sigma}}_{rr}
    =\mathbf{K}_{rr}
    -\mathbf{K}_{rd}\mathbf{C}_{\rm total}^{-1}
    \mathbf{K}_{dr},
\end{equation}
where $\mathbf{K}_{dr}=\mathbf{K}_{rd}^{T}$. Both the posterior mean $\overline{\mathbf{f}}_r$ and the posterior covariance $\overline{\boldsymbol{\Sigma}}_{rr}$ are conditional on the particular realization of the joint parameter vector $\boldsymbol{\phi}_{\rm joint}$.

Although the three latent fields are independent a priori, conditioning on the joint BAO and SN measurements generally induces nonzero posterior cross-covariances between them through their shared contributions to the observational channels. These 
cross-covariances are retained in the joint posterior 
predictive distribution, allowing the correlated uncertainties 
to be consistently propagated into the reconstructed 
null-test statistics.

We note that the  BAO and SN measurements are defined on their respective 
redshift grids, $\mathbf{z}_{\rm B}$ and $\mathbf{z}_{\rm S}$, 
which need not coincide. The joint GP framework described above 
allows the underlying functions to be reconstructed on a common 
prediction grid, with their uncertainties and cross-covariances 
consistently propagated to the reconstructed statistics 
$\mathcal{Q}(z,z_*)$ and $\mathcal{E}(z,z_*)$.

\begin{figure*}[!ht]
 \centering
 \includegraphics[width=0.492\textwidth]{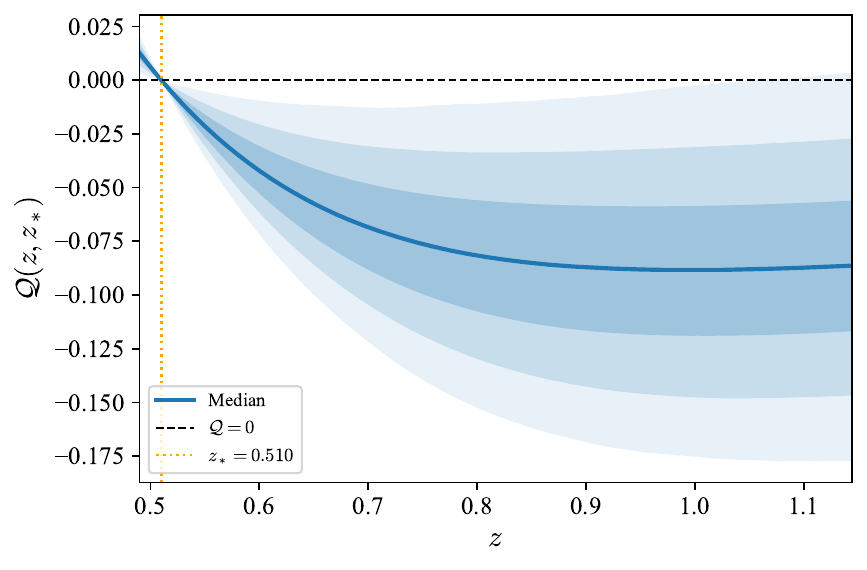}\hfill
 \includegraphics[width=0.492\textwidth]{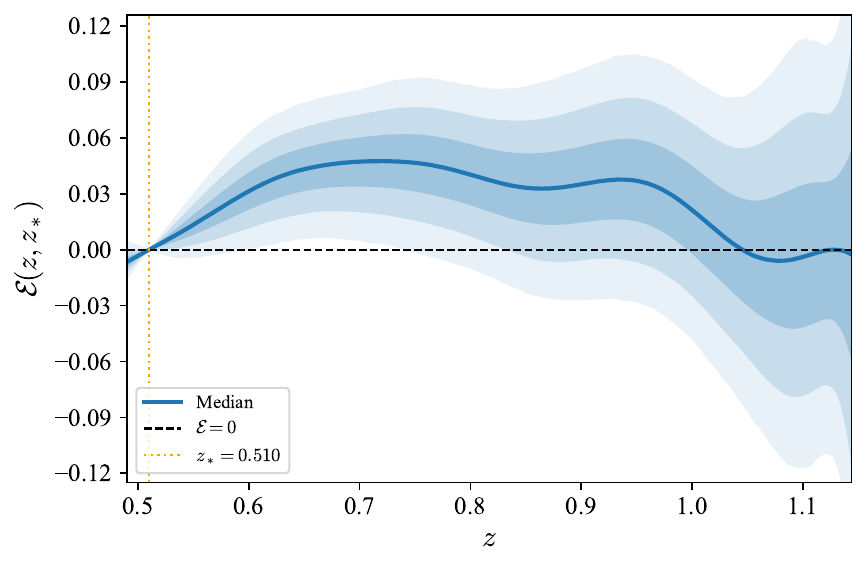}
 \caption{\justifying Joint reconstruction of the differential Alcock--Paczy\'nski
 statistic $\mathcal{Q}$ (left) and the logarithmic distance-duality
 ratio $\mathcal{E}$ (right) for $z_\ast=0.510$. Solid curves show
 posterior means. Shading denotes the  $1\sigma$, $2\sigma$,
 and $3\sigma$ bands. Both statistics vanish at the pivot by construction.
 The panels have different vertical scales.}
 \label{fig:APE_joint_curves}
\end{figure*}

The joint GP reconstruction provides the conditional mean
and covariance of the latent fields $s(z)$, $y(z)$, and
$v(z)$, and hence of the transverse distance field
$x(z)=s(z)+y(z)$. While the reconstruction of
$\mathcal{E}(z,z_\ast)$ requires only the latent field
$v(z)$, the construction of $\mathcal{Q}(z,z_\ast)$
additionally requires an estimate of the fiducial AP
parameter $t(z)$ at both $z$ and $z_\ast$. We adopt
a spatially flat $\Lambda$CDM cosmology as our fiducial model as in Eq.~\ref{Eq: Fiducial_cosmology_LCDM_model}, for which the fiducial AP prediction $t(z;\Omega_{m0})$ depends only on $\Omega_{m0}$. Since the fiducial cosmological parameters are inferred from the same observations that enter the GP reconstruction, the statistical dependence between the two estimates must be taken into account. 

In the previous section on the  study of the differential AP test using only BAO data we have seen that the qualitative features obtained using the  two uncertainty propagation procedures namely the \textit{sequential ensemble} and \textit{parallel bootstrap} method were the same. 
Thus, for the joint APE analysis we adopt only the \textit{sequential ensemble} method.

For each retained sample
$\boldsymbol{\phi}_{\rm joint}^{(k)}$ of the joint GP
parameter posterior, we evaluate the conditional mean
$\overline{\mathbf{s}}_{\rm B}^{(k)}$ and covariance
$\overline{\boldsymbol{\Sigma}}_{ss,\rm B}^{(k)}$
of the latent field $s(z)$ at the observed BAO
redshifts $\mathbf{z}_{\rm B}$. These quantities are
obtained from the corresponding blocks of the joint
GP posterior predictive distribution and therefore
incorporate the information supplied by both BAO and
SN~Ia observations.

We subsequently perform a separate flat $\Lambda$CDM fit for each retained GP parameter sample using the conditional Gaussian likelihood. The corresponding joint posterior of $hr_d$, $\Omega_{m0}$, and $b$ is sampled using MCMC. For each $k^{\rm th}$ GP parameter sample, we thus obtain an ensemble of samples $\Omega_{m0}^{(k,j)}$ from the conditional posterior of $\Omega_{m0}$, marginalized over $hr_d$ and $b$, where $j$ labels the individual posterior draws.
For each such sample, we evaluate the fiducial function $t(z;\Omega_{m0}^{(k,j)})$ on the common reconstruction grid $\mathbf{z}_r$. We simultaneously draw joint realizations $\mathbf{f}_r^{(k,j)}$ of the latent fields
from the GP posterior corresponding to
$\boldsymbol{\phi}_{\rm joint}^{(k)}$. The reconstructed and fiducial quantities are subsequently paired within each GP parameter realization to construct the two null statistics.

\subsubsection*{Joint reconstruction of the APE statistics}

Having obtained paired realizations of the latent fields
and the fiducial cosmological parameters, the subsequent
numerical construction of the APE statistics is identical
for the two methods. Denoting each paired realization
by $n$, we evaluate
\begin{equation}
\begin{aligned}
\mathcal{Q}^{(n)}(z,z_\ast)
=s^{(n)}(z)-s^{(n)}(z_\ast)
-t(z;\Omega_{m0}^{(n)})
+t(z_\ast;\Omega_{m0}^{(n)}),
\end{aligned}
\end{equation}
and
\begin{equation}
\mathcal{E}^{(n)}(z,z_\ast)
=v^{(n)}(z)-v^{(n)}(z_\ast).
\end{equation}
Both statistics are evaluated using the same joint
realization of the latent fields and a common pivot
redshift. This preserves the posterior correlations
between $s(z)$ and $v(z)$ induced by the joint BAO
and SN~Ia observations, as well as the correlations
between the reconstructed quantities at different
redshifts, including the pivot.

We repeat this procedure for all paired realizations
and construct an ensemble of $\mathcal{Q}(z,z_\ast)$
and $\mathcal{E}(z,z_\ast)$ curves. At every redshift, we compute the median
and the corresponding percentiles of the empirical
distributions of the two statistics. The solid curves
in the reconstruction plots represent the 
medians, while the shaded regions correspond to the
percentile intervals associated with the $1\sigma$,
$2\sigma$, and $3\sigma$ probability levels. This
procedure naturally accommodates possible asymmetries
in the reconstructed distributions without assuming
Gaussianity.

\subsection{Results and Discussions for the joint APE Test}
\label{sec:APE_joint_results}

The BAO-only reconstruction shows a broad minimum in the
differential AP statistic near $z\simeq1$. To understand this
feature, we compare the evolution of $D_L/(1+z)$ inferred from
Type~Ia supernovae (SNe~Ia) with two estimates of the relative
transverse comoving distance. Transverse BAO provide one estimate
directly. Radial BAO, combined with the fitted AP evolution,
provide the other. The joint Alcock--Paczy\'nski and Etherington (APE)
test places all three distance ratios on a common scale and tracks
their relative ordering with redshift.

\begin{figure*}[t]
    \centering
    \includegraphics[height=0.366\textwidth]{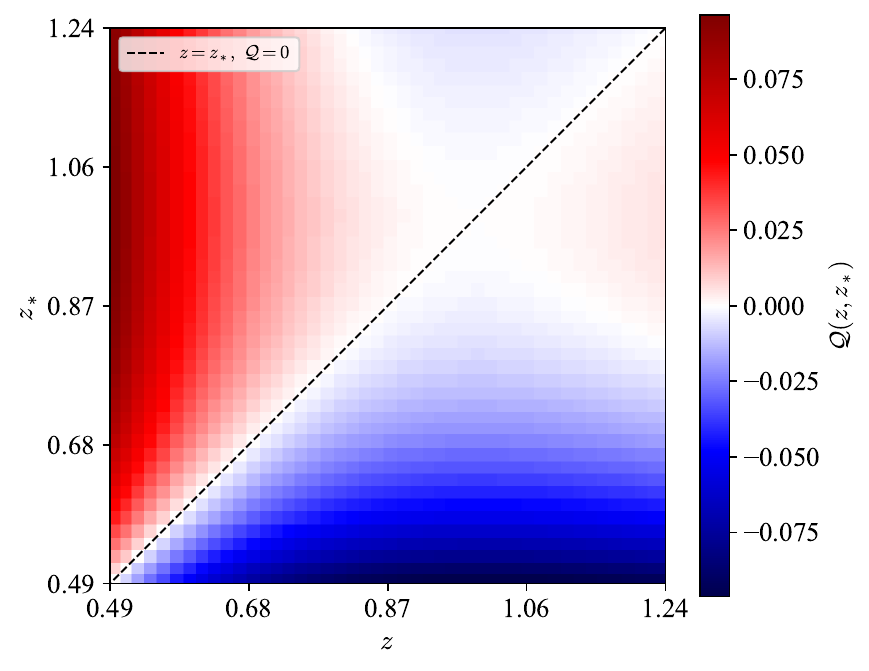}\hfill
    \includegraphics[height=0.366\textwidth]{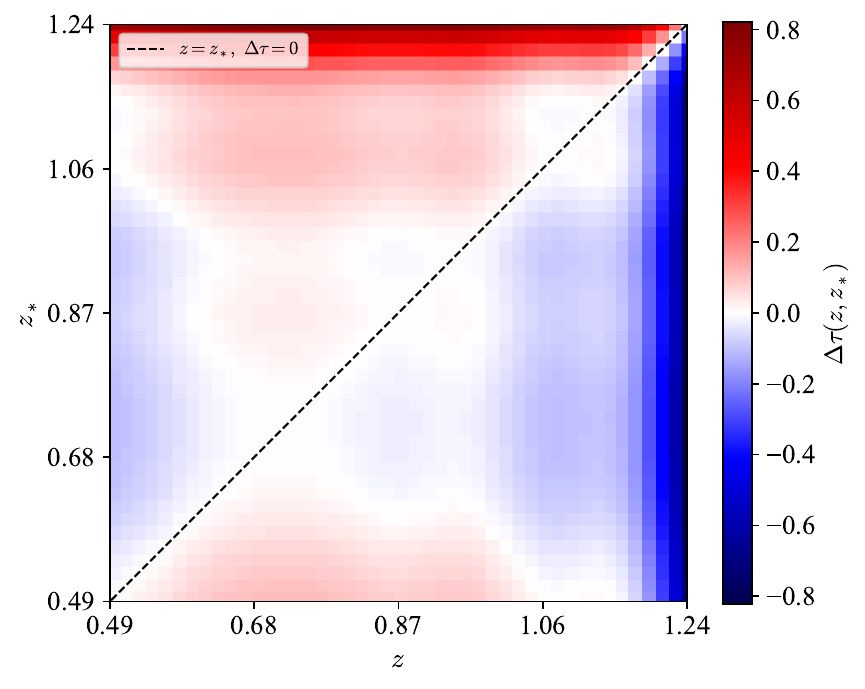}
    \caption{\justifying  Medians of $\mathcal{Q}(z,z_\ast)$ (left)
    and the effective optical-depth difference
    $\Delta\tau(z,z_\ast)=2\mathcal{E}(z,z_\ast)$ (right).
    Each row fixes the pivot. Red and blue denote positive and
    negative contrasts, respectively, on different scales in the
    two panels. Exchanging the redshifts reverses the sign, so the
    diagonal vanishes. The colours encode amplitude, with no
    information about the uncertainty.}
    \label{fig:APE_joint_maps}
\end{figure*}

We retain the BAO-only pivot $z_\ast=0.510$, the lowest effective
redshift of the anisotropic DESI DR2 BAO measurements~\cite{DESI2025}.
This choice permits a direct comparison with the preceding analysis
and avoids extrapolating the BAO distances to the pivot. With
$F_{\rm AP}=D_M/D_H$ and
$\mathcal{A}=F_{\rm AP}/F_{\rm AP}^{\rm fid}$, we reconstruct
\begin{equation}
    \begin{aligned}
        \mathcal{Q}(z,z_\ast)
        &=\ln\frac{\mathcal{A}(z)}{\mathcal{A}(z_\ast)},\\
        \mathcal{E}(z,z_\ast)
        &=\ln\frac{\eta(z)}{\eta(z_\ast)},\qquad
        \eta(z)=\frac{D_L(z)}{(1+z)D_M(z)} .
    \end{aligned}
    \label{eq:APE_joint_contrasts}
\end{equation}
The two null conditions require, respectively, that $F_{\rm AP}$
evolve as in the fitted flat $\Lambda$CDM model and that $\eta$
remain constant. A constant offset in either logarithmic ratio
cancels. In particular, $\mathcal{E}=0$ cannot distinguish
$\eta=1$ from any other constant value.

Figure~\ref{fig:APE_joint_curves} shows how the two statistics
evolve away from the pivot. We focus on the common range
$0.510\leq z\leq1.144$. The median $\mathcal{Q}$ falls to
approximately $-0.067$ by $z=0.706$ and reaches a broad minimum
of about $-0.085$ near $z\simeq0.95$--$1.0$. It changes little
thereafter, remaining between $-0.085$ and $-0.083$ over
$0.90\lesssim z\lesssim1.14$. The broad suppression seen with BAO
alone therefore persists in the joint reconstruction. Between
the pivot and these redshifts, $F_{\rm AP}$ grows by a smaller
factor than the fitted model predicts. The sign of $\mathcal{Q}$
alone leaves the absolute offset from the model at either
endpoint undetermined.

The median $\mathcal{E}$ rises to about $0.049$ near $z\simeq0.72$
and stays between $0.034$ and $0.049$ over
$0.70\lesssim z\lesssim0.97$. It then falls towards zero near
$z\simeq1.04$. At $1.05\lesssim z\leq1.144$ the median remains
within about $0.006$ of zero and the uncertainty grows rapidly.
Thus the two contrasts behave differently above $z\simeq1$.
The AP contrast remains negative while the SN~Ia and transverse
BAO distances become consistent with the same relative evolution.

The  $3\sigma$ bands exclude zero for both statistics
over approximately $0.60\lesssim z\lesssim0.75$. At $z=0.80$,
zero remains outside the $3\sigma$ band for $\mathcal{Q}$ and
lies between the $2\sigma$ and $3\sigma$ bands for $\mathcal{E}$.
By $z\simeq0.85$, the $2\sigma$ band for $\mathcal{E}$ includes
zero. The two statistics share the transverse BAO distance and
the pivot, so these  comparisons are correlated.

\subsection{Redshift dependence of the contrast}
\label{sec:APE_joint_redshifts}

A large contrast relative to $z_\ast=0.510$ can persist even
where the underlying ratios change very little. To identify
where most of the change occurs, we compare pairs of redshifts
across the reconstruction grid. For either
$\mathcal{X}\in\{\mathcal{Q},\mathcal{E}\}$, changing the pivot
from $z_a$ to $z_b$ gives $\mathcal{X}(z,z_b)=\mathcal{X}(z,z_a)-\mathcal{X}(z_b,z_a)$.
For each realization this is a vertical translation, leaving the
slope and the positions of any extrema unchanged. The translation
varies among realizations. We therefore form the differences within
each realization before evaluating the median and percentiles at
the new pivot.

Figure~\ref{fig:APE_joint_maps} shows the reconstructed medians for $\mathcal{Q}(z,z_\ast)$ and $\Delta\tau(z,z_\ast)$ in $z_\ast-z$ plane. Pairing a pivot near $0.51$ with $z\simeq0.70$--$0.95$ gives negative $\mathcal{Q}$ and positive $\Delta\tau$. When both redshifts lie within this intermediate range, the median contrasts are much smaller, typically $|\mathcal{Q}|\lesssim0.02$ and $|\mathcal{E}|\lesssim0.015$. For example, with
$z_\ast=0.706$ and $z=0.934$ the maps show that 
$\mathcal{Q}\simeq-0.018$ and $\mathcal{E}\simeq-0.009$.
The opposite signs relative to $0.510$ therefore do not imply opposite slopes throughout the intermediate-redshift range. Much of the change in both ratios has already occurred by $z\simeq0.70$.
This dependence on the redshift pair matters for comparisons with other analyses.  For the pair $(0.706,0.934)$ our median change in $\eta$ is also only about $1\%$. This agrees  with earlier studies ~\cite{Das2026} with $z_\ast=0.706$ that found the data to be consistent with constant $\eta$.  A quantitative comparison requires matching the SN~Ia samples, redshift pairs and treatment
of covariance.

The maps extend beyond the common range of the fixed-pivot curves.
Below $z=0.510$ the GP extrapolates the anisotropic BAO distances.
At the other boundary, the large contrasts near $z\simeq1.24$ in
the optical-depth map lie beyond the range shown for
$\mathcal{E}$ in Fig.~\ref{fig:APE_joint_curves}. We restrict the
joint interpretation to the common range.

\subsection{Physical interpretation of the joint signal}
\label{sec:APE_joint_physics}

The AP test compares the transverse and radial BAO distances,
while the Etherington test compares the SN~Ia and transverse BAO
distances. Neither test alone compares SNe~Ia with radial BAO.
The joint reconstruction supplies this comparison and quantifies
the probability that the SN~Ia estimate lies between the two BAO
estimates. To make this explicit, we define
\begin{equation}
    \begin{aligned}
        R_M &\equiv \frac{D_M(z)}{D_M(z_\ast)},\\
        R_H &\equiv \frac{D_H(z)}{D_H(z_\ast)}
                  \frac{F_{\rm AP}^{\rm fid}(z)}
                       {F_{\rm AP}^{\rm fid}(z_\ast)},\\
        R_{\rm SN} &\equiv \frac{D_L(z)}{D_L(z_\ast)}
                       \frac{1+z_\ast}{1+z}.
    \end{aligned}
    \label{eq:APE_joint_distance_ratios}
\end{equation}
Transverse BAO measure $R_M$ directly. Radial BAO predict the
same ratio if the AP evolution follows the fitted model, in
which case $R_H=R_M$. Further if $\eta$ is constant, then SN Ia observations would give $R_{\rm SN}=R_M$. We impose neither equality in
the reconstruction. The three comparisons are
\begin{equation}
    \begin{aligned}
        \mathcal{Q}&=\ln(R_M/R_H),\\
        \mathcal{E}&=\ln(R_{\rm SN}/R_M),\\
        \mathcal{Q}+\mathcal{E}&=\ln(R_{\rm SN}/R_H).
    \end{aligned}
    \label{eq:APE_joint_closure}
\end{equation}
Only two contrasts are algebraically independent. The signs
$\mathcal{Q}<0$ and $\mathcal{E}>0$ place $R_M$ below both
other estimates but leave their mutual ordering undetermined.
The sign of the sum resolves this ambiguity. The sum measures
the change from $z_\ast$ to $z$ in the logarithm of
$D_L H/[c(1+z)F_{\rm AP}^{\rm fid}]$. The transverse distance
cancels explicitly.

\begin{figure}[t]
    \centering
    \includegraphics[width=\columnwidth]{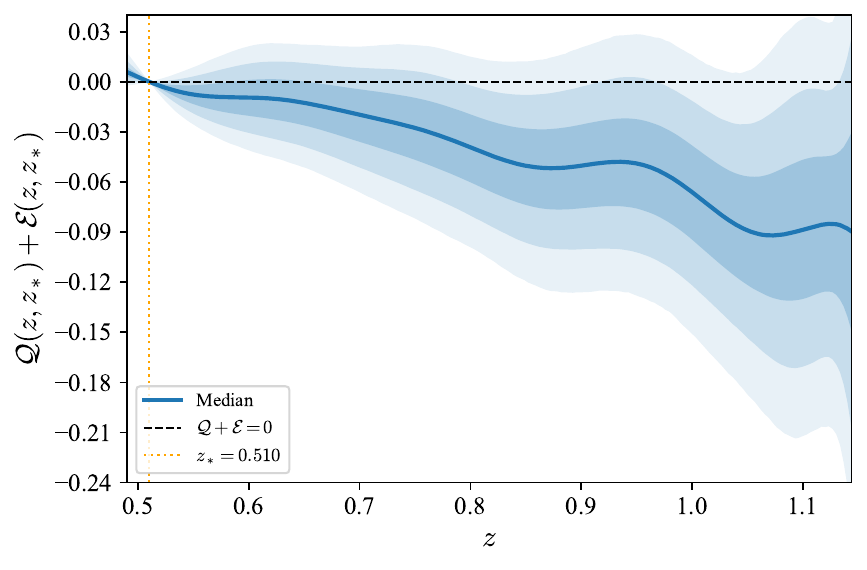}
    \caption{\justifying Median and percentile bands of $\mathcal{Q}+\mathcal{E}$ for $z_\ast=0.510$, computed by
    summing the paired contrasts in each realization. The dashed
    line corresponds to $R_{\rm SN}=R_H$. Negative values place
    the SN~Ia distance ratio below the prediction from radial BAO
    and the fitted AP evolution. The explicit transverse BAO
    distance cancels in this comparison.}
    \label{fig:APE_joint_sum}
\end{figure}

For $z_\ast = 0.510$, Figure~\ref{fig:APE_joint_sum} shows that the median sum is
negative throughout $0.510<z\leq1.144$. It lies close to zero
near $z=0.60$, falls from about $-0.017$ to $-0.049$ between
$z=0.70$ and $0.87$, and changes little up to $z\simeq0.95$.
It then reaches about $-0.09$ near $z\simeq1.07$. Zero lies
outside the  $2\sigma$ band over parts of
$0.8\lesssim z\lesssim0.9$ and $1.0\lesssim z\lesssim1.1$,
but remains inside the $3\sigma$ band throughout.

Over $0.70\lesssim z\lesssim0.97$, the median ratios place the
SN~Ia estimate about $3.5$--$5\%$ above the transverse BAO
estimate and about $2$--$5\%$ below the radial BAO prediction.
For example, at $z=0.80$ the medians of $\mathcal{Q}$ and
$\mathcal{Q}+\mathcal{E}$ are $-0.079$ and $-0.037$.
Exponentiating each gives the relative distances, normalized
to $R_H$,
\begin{equation}
    R_M:R_{\rm SN}:R_H \simeq 0.924:0.964:1 .
    \label{eq:APE_joint_ordering}
\end{equation}
Here the SN~Ia estimate lies roughly halfway between the BAO
estimates. At $z\simeq0.70$ it is closer to the radial prediction,
whereas above $z\simeq1.04$ it approaches the transverse estimate.

The sum also tests a possible observational origin of the
opposite signs. A multiplicative shift $R_M\to kR_M$ adds
$\ln k$ to $\mathcal{Q}$ and subtracts it from $\mathcal{E}$,
leaving their sum unchanged at fixed $R_H$ and $R_{\rm SN}$.
Starting from agreement among all three estimates, a shift in
the transverse distance alone would therefore produce
$\mathcal{Q}=-\mathcal{E}$. The negative median sum indicates
a residual between SNe~Ia and radial BAO that such a shift
cannot generate at fixed reference. The fitted AP curve can
itself respond to changes in the BAO data, so this cancellation
does not remove all statistical dependence on transverse BAO.

For a given redshift pair, we form the sum within each paired realization before computing
its median and percentiles. This retains the covariance induced
by the shared distances, the pivot, and the fit of the fiducial
model to the same data.

\begin{figure}[t]
    \centering
    \includegraphics[width=\columnwidth]{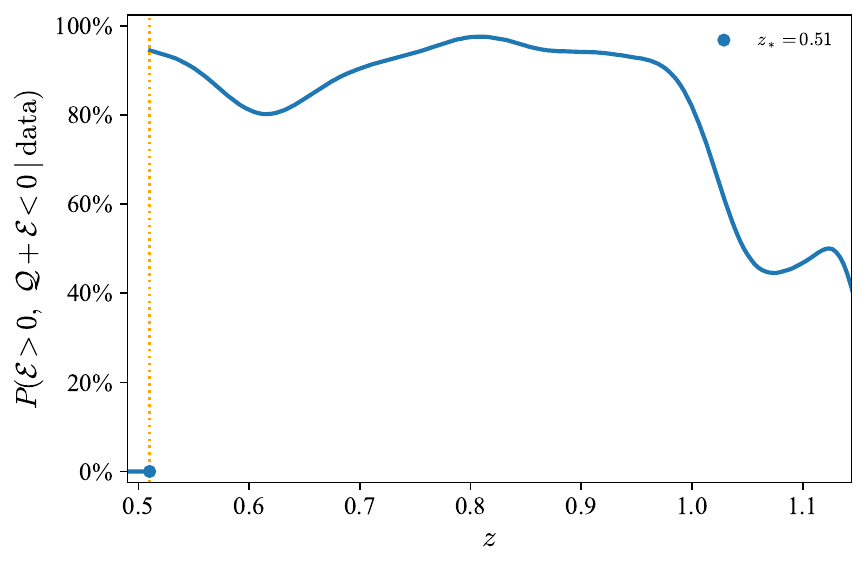}
    \caption{\justifying  Probability of $R_M<R_{\rm SN}<R_H$ at
    $z_\ast=0.510$, estimated from the fraction of paired
    realizations satisfying both inequalities. At the pivot all
    three ratios equal unity, so the probability of strict
    ordering is exactly zero.}
    \label{fig:APE_joint_probability}
\end{figure}

To quantify how often the SN~Ia estimate falls between the
two BAO estimates in this order, we evaluate
\begin{equation}
    \begin{aligned}
        P(z)&\equiv P(R_M<R_{\rm SN}<R_H\mid{\rm data})\\
        &=P(\mathcal{E}>0,\,
           \mathcal{Q}+\mathcal{E}<0\mid{\rm data}).
    \end{aligned}
    \label{eq:APE_joint_probability}
\end{equation}
At each redshift, we count the fraction of paired realizations satisfying both conditions. Separate marginal intervals cannot supply this probability.

\begin{table}[t]
    \centering
    \renewcommand{\arraystretch}{1.18}
    \setlength{\tabcolsep}{2.4pt}
    \begin{tabular*}{\columnwidth}{@{\extracolsep{\fill}}ccccc@{}}
        \hline\hline
        $z$ & $R_M/R_H\%$ & $R_{\rm SN}/R_M\%$ &
        $R_{\rm SN}/R_H\%$ & $P(z)\%$\\
        \hline
        $0.60$--$0.70$ & $93.6$--$96.0$ & $103.3$--$105.0$ & $98.3$--$99.2$ & $79$--$92$\\
        $0.70$--$0.80$ & $92.4$--$93.6$ & $104.3$--$105.0$ & $96.4$--$98.3$ & $91$--$98$\\
        $0.80$--$0.90$ & $91.9$--$92.4$ & $103.5$--$104.3$ & $95.2$--$96.4$ & $94$--$98$\\
        $0.90$--$0.97$ & $91.8$--$91.9$ & $103.6$--$104.1$ & $95.1$--$95.6$ & $91$--$95$\\
        $0.97$--$1.05$ & $91.8$--$91.9$ & $99.8$--$103.6$ & $91.7$--$95.1$ & $47$--$92$\\
        $1.05$--$1.144$ & $91.9$--$92.0$ & $99.4$--$100.2$ & $91.3$--$92.1$ & $41$--$50$\\
        \hline\hline
    \end{tabular*}
    \caption{\justifying Relative distances and ordering probabilities for
    $z_\ast=0.510$. The three ratio columns give the approximate
    range of  medians.
    The last column gives the range of $P(\mathcal E > 0 , \mathcal E + \mathcal Q < 0 ,  z)$. The ranges
    describe variation with redshift within each row.}
    \label{tab:APE_joint_pairs}
\end{table}

Figure~\ref{fig:APE_joint_probability} and
Table~\ref{tab:APE_joint_pairs} show that the strongest support
for the ordering occurs at intermediate redshifts. After a dip
to about $80\%$ near $z=0.61$, $P(z)$ exceeds approximately
$90\%$ at each redshift over $0.70\lesssim z\lesssim0.97$.
It reaches $95$--$98\%$ over $0.76\lesssim z\lesssim0.85$,
peaking near $z\simeq0.80$--$0.81$. It then falls to about
$82\%$ at $z=1$ and to roughly $40$--$50\%$ over
$1.05\lesssim z\leq1.144$.

The most negative sum and the most probable ordering occur at
different redshifts. Near $z=0.60$ the SN~Ia estimate lies
clearly above $R_M$, but its separation from $R_H$ is small.
Near $z=1.07$ the separation from $R_H$ is larger, while the
sign of $\mathcal{E}$ is poorly determined. Near $z=0.80$ the
data favour both inequalities simultaneously. This distinction
is accessible only by following the two comparisons together.

Changing the expansion history can alter $F(z)$ while
preserving $D_L=(1+z)D_M$ and hence $\mathcal{E}=0$.
Attenuating the SN~Ia flux can increase $\mathcal{E}$ while
leaving the geometric AP ratio unchanged. If the AP evolution
is fiducial, attenuation alone gives $\mathcal{Q}=0$. With
otherwise unbiased distances, neither effect alone reproduces
both median contrasts at intermediate redshifts.

\paragraph{Distance duality and cosmic opacity.}
If the unattenuated distances obey distance duality and the
only change in flux arises from an optical depth $\tau(z)$,
a standardized source of luminosity $L$ has observed
flux~\cite{More2009}
\begin{equation}
    f_{\rm obs}(z)
    =\frac{L\,e^{-\tau(z)}}{4\pi[D_L^{\rm geo}(z)]^2},
    \quad D_L^{\rm geo}(z)=(1+z)D_M(z).
    \label{eq:APE_joint_flux}
\end{equation}
Neglecting attenuation gives
$D_L^{\rm obs}=D_L^{\rm geo}e^{\tau/2}$. The unknown constant
relative calibration cancels, leaving
\begin{equation}
    \begin{aligned}
        \Delta\tau(z,z_\ast)
        \equiv\tau(z)-\tau(z_\ast)
        =2\ln\frac{\eta(z)}{\eta(z_\ast)}
        =2\mathcal{E}(z,z_\ast).
    \end{aligned}
    \label{eq:APE_joint_opacity}
\end{equation}
Over $0.70\lesssim z\lesssim0.97$, the median values correspond
to an effective $\Delta\tau\simeq0.07$--$0.10$ relative to
$z_\ast=0.510$. If entirely due to attenuation, this would
imply a relative transmission of about $91$--$93\%$, or
$0.07$--$0.11$~mag of additional dimming. The optical-depth
map in Fig.~\ref{fig:APE_joint_maps} thus expresses the same
information as $\mathcal{E}$ on a physically useful scale.

Cumulative absorption with a nonnegative absorption coefficient
requires a nondecreasing optical depth. The decline in the
median $\mathcal{E}$ above $z\simeq0.95$ would run counter to
this expectation if established. The widening intervals leave
the decline uncertain. Evolution of the standardized SN~Ia
luminosity or a redshift-dependent distance bias can also change
the inferred $\eta$~\cite{Das2026}. The differential test is
insensitive to constant attenuation.

\paragraph{Physical implications of the joint APE reconstruction.}
The joint APE analysis reveals a redshift-dependent
relationship among the three distance estimates that
neither the AP nor the Etherington test can establish
individually. For $z_\ast=0.510$, the ordering
$R_M<R_{\rm SN}<R_H$ is supported by over $90\%$ of
the paired realizations at each redshift over
$0.70\lesssim z\lesssim0.97$, reaching approximately
$97$--$98\%$ near $z\simeq0.8$. However, adopting
$z_\ast=0.706$ substantially reduces the posterior
support for this ordering. In particular, at the
measured BAO redshift $z=0.934$, the probability
decreases from approximately $93\%$ to $25\%$.
Taken together, the reconstructed means and joint
probabilities suggest that much of the observed
contrast develops between $z=0.510$ and $z=0.706$,
although a possible contribution from systematic
effects in the lowest anisotropic BAO bin \cite{Andrade2025,OColgainDR1,Purba_Mukherjee-Anjan_sen_GPR_2024,OColgainDR2,Chaudhary2025,LopezHernandez2026,Pantos2026} remains
unestablished.

Interestingly, for $z_\ast=0.510$, over $0.90\lesssim z\lesssim1.14$,
the nearly constant negative value of $\mathcal{Q}$
indicates that the transverse BAO distance and the
corresponding prediction from radial BAO exhibit
approximately the same fractional evolution.
Meanwhile, the decline of $\mathcal{E}$ towards zero
suggests a slower relative growth of the reduced
SN~Ia luminosity distance $D_L/(1+z)$.
Consequently, the SN~Ia estimate moves from approximately
midway between the two BAO estimates towards the
transverse one, while the AP departure persists.

The negative central value of $\mathcal{Q}+\mathcal{E}$
further suggests that a systematic shift in the
transverse BAO distance alone may be insufficient to
explain the observed pattern at fixed fiducial reference.
A modification of the expansion history that preserves
distance duality cannot, by itself, account for the
inferred evolution of $\mathcal{E}$. Its apparent
decline is also difficult to reconcile with conventional
cumulative photon absorption, for which the optical
depth is expected to be nondecreasing with
redshift~\cite{More2009}. Redshift-dependent evolution
of the standardized SN~Ia luminosity~\cite{Das2026},
correlated systematic effects in the BAO distances,
or statistical fluctuations in the reconstruction
could produce such behaviour.

However, an overestimation of $D_M$ accompanied by an underestimation
of $D_H$ at the pivot can therefore reproduce the sign
pattern $\mathcal{Q}<0$, $\mathcal{E}>0$ and
$\mathcal{Q}+\mathcal{E}<0$ observed at intermediate
redshifts. Such oppositely directed fluctuations are
favoured by the negative correlation ($\rho=-0.459$)
between the two DESI DR2 distance measurements at
$z=0.510$~\cite{DESI2025}. This provides a possible
observational explanation for the observed ordering without
invoking evolving dark energy or a violation of distance
duality.

\section{Summary and conclusions}

In this work, we have introduced the joint
Alcock--Paczy\'nski and Etherington (APE) test to
investigate the relative evolution of cosmic expansion
geometry and the distance-duality relation using
anisotropic DESI DR2 BAO and SN~Ia observations.
The differential AP statistic $\mathcal{Q}$ quantifies
the redshift evolution of the departure of the AP
parameter from its fiducial prediction, while
$\mathcal{E}$ measures the corresponding evolution
of the distance-duality ratio. The joint analysis
addresses a fundamental observational question.
When transverse and radial BAO measurements imply
different relative distances for a given expansion
history, which of these estimates does the SN~Ia
Hubble diagram favour, and how does this preference
evolve with redshift?

By jointly reconstructing $\mathcal{Q}$ and
$\mathcal{E}$ using Gaussian process regression,
we establish three interrelated comparisons among
the transverse BAO distance, the distance inferred
from radial BAO and the fitted AP evolution, and
the reduced SN~Ia luminosity distance. The explicit
cancellation of the transverse distance in
$\mathcal{Q}+\mathcal{E}$ allows us to investigate
whether a common transverse-distance offset can
account for the observed departures. Retaining the
covariance between the two diagnostics further
allows us to quantify the relative ordering of
the three distance estimates, providing information
that neither consistency test can yield individually.

The principal observational finding is the emergence
of a common pattern in the reconstructed AP and
Etherington diagnostics over the intermediate-redshift
range $0.6\lesssim z\lesssim1.0$. Relative to the
pivot $z_\ast=0.510$, the suppression of the AP
parameter with respect to its fiducial evolution
is accompanied by an enhancement of the
distance-duality ratio. The ordering
$R_M<R_{\rm SN}<R_H$ is supported by more than
approximately $90\%$ of the paired realizations
at each redshift over $0.70\lesssim z\lesssim0.97$,
reaching approximately $97$--$98\%$ near $z\simeq0.8$.

An important outcome of the differential construction
is the distinction between the redshift interval
over which a discrepancy develops and the interval
over which it remains apparent. Much of the
reconstructed contrast develops between $z=0.510$
and $z=0.706$, whereas the strongest support for
the ordering of the three distance estimates occurs
at higher redshifts. Furthermore, over
$0.90\lesssim z\lesssim1.14$, the fractional separation
between the two BAO estimates remains nearly constant,
while the median SN~Ia distance moves from approximately
midway between them towards the transverse BAO estimate.
The differing evolution of the two diagnostics
therefore provides additional information about
the possible origin of the observed discrepancies.

The BAO-only reconstruction of the deceleration
parameter, assuming spatially flat FLRW geometry,
further suggests an earlier onset of cosmic
acceleration than predicted by the best-fitting
$\Lambda$CDM model. The proximity of the reconstructed
features in the APE statistics to the epoch of
the acceleration transition is particularly
intriguing. However, the present uncertainties
preclude a statistically compelling inference of
a modified acceleration history or a causal
connection between these features.

A modification of the expansion history that
preserves distance duality cannot, by itself,
account for an evolution of $\mathcal{E}$.
Similarly, the negative median value of
$\mathcal{Q}+\mathcal{E}$ suggests that a shift
in the transverse BAO distance alone may be
insufficient to explain the observed pattern at
fixed fiducial reference. Correlated fluctuations
in the radial and transverse BAO measurements,
particularly at the lowest anisotropic BAO redshift,
redshift-dependent evolution of the standardized
SN~Ia luminosity, and photon propagation effects
remain possible contributors. The increasing
reconstruction uncertainties at higher redshifts
further limit the physical interpretation of
these features. Moreover, the ordering probabilities
at individual redshifts do not establish a global
departure from the joint null hypothesis.

The principal contribution of the APE test is
its ability to identify where discrepancies among
cosmological distance measurements develop, how
they evolve, and which distance comparisons
contribute to them. This distinction is particularly
relevant to the interpretation of emerging evidence
for dynamical dark energy from combined BAO and
SN~Ia observations. As the precision and redshift
sampling of these measurements improve, the joint
APE test can help establish whether departures
from the fiducial expansion geometry are accompanied
by an independent evolution in the relation between
geometric and luminosity distances.

\section*{AI Use Disclosure}
The authors acknowledge the use of generative artificial intelligence tools, including ChatGPT 6.2 (OpenAI), for code development, debugging, grammar check and improving the presentation of the manuscript. The authors take full responsibility for the scientific accuracy, results, and conclusions presented in this work.

\section*{Acknowledgments}
TGS acknowledges the financial support from the ARG-MATRICS project ANRF/ARGM/2025/002607/TS.

\bibliographystyle{apsrev4-2}
\bibliography{references}
\end{document}